\documentclass[sigconf,nonacm]{chronosarxiv}

\usepackage{subfig}
\usepackage{tikz}
\usepackage{amsmath}
\usepackage{xcolor}
\usepackage{multirow}

\usepackage{booktabs} 

\usepackage{xspace}
\usepackage{algorithm}
\usepackage[noend]{algorithmic}

\usepackage{wasysym}
\usepackage{pifont}

\usepackage{tabularx}
\usepackage{wrapfig}
\usepackage{placeins}
\usepackage{siunitx}

\newcommand{\name}{ChronosDet\xspace}

\newcommand{\WRITING}[1]{\textcolor[rgb]{0.00,0.60,0.00}{---writing workspace---}}

\usepackage{ragged2e}

\title{\name: Toward Early-Stage Rug Pull Detection via Historical Lineage Tracing}

\newcommand{\chronosAuthorLine}{}
\newcommand{\numberedAuthor}[2]{\author{#1}\ifdefempty{\chronosAuthorLine}{}{\gappto{\chronosAuthorLine}{, }}\gappto{\chronosAuthorLine}{\mbox{#1\textsuperscript{#2}}}}
\numberedAuthor{Yating Liu}{1}
\numberedAuthor{Hao Wu}{1}
\numberedAuthor{Yixin Xu}{1}
\numberedAuthor{Yue Li}{1}
\numberedAuthor{Shucheng Li}{2}
\numberedAuthor{Fengyuan Xu}{1\textdagger}
\authornote{Corresponding author.}
\numberedAuthor{Sheng Zhong}{1}
\renewcommand{\shortauthors}{Liu et al.}

\makeatletter
\if@ACM@anonymous\else
  \renewcommand{\@mkauthors}{\gdef\@currentauthors{}\global\setbox\mktitle@bx=\vbox{\hsize=\textwidth
      \unvbox\mktitle@bx\par\medskip
      \centering
      {\@authorfont\chronosAuthorLine\par}{\@affiliationfont
        \textsuperscript{1}State Key Laboratory of Novel Software Technology,
        Nanjing University, Nanjing 210023, China\par
        \textsuperscript{2}The School of Computer Science and Engineering,
        Central South University, China\par
        \{\href{mailto:yatingliu@smail.nju.edu.cn}{yatingliu},
        \href{mailto:yixin-xu@smail.nju.edu.cn}{yixin-xu},
        \href{mailto:652024330014@smail.nju.edu.cn}{652024330014}\}@smail.nju.edu.cn\par
        \href{mailto:shuchengli@csu.edu.cn}{shuchengli@csu.edu.cn},
        \{\href{mailto:hao.wu@nju.edu.cn}{hao.wu},
        \href{mailto:fengyuan.xu@nju.edu.cn}{fengyuan.xu},
        \href{mailto:zhongsheng@nju.edu.cn}{zhongsheng}\}@nju.edu.cn\par
      }\medskip
    }}
\fi
\makeatother

\begin{document}

\begin{abstract}
    Deployment-time rug pull detection is challenging because newly deployed tokens have not yet exhibited observable on-chain behavior, leaving target-side risk evidence sparse and largely unavailable.
    The key challenge is therefore not training a more complex classifier, but acquiring predictive evidence before such behavior emerges. Existing code-based methods rely primarily on expert-defined rules and struggle with previously unseen rug pull patterns, while transaction-based methods require post-deployment activity and may miss the short intervention window of rapidly executed attacks.
    Our key insight is that predictive evidence can be recovered from historical lineages before target behavior appears, where funding relationships provide economic evidence and code reuse provides artifact evidence.
    We therefore formulate this task as historical lineage tracing and propose \name. Under a strict deployment-time evidence cutoff, \name uses a Historical Economic Behavior Graph (HEBG) to recover funding-side evidence and a Historical Token Fingerprint Graph (HTFG) to recover code-side evidence. A lightweight fusion module then integrates the two branches for final prediction.
    In experiments, \name achieves an F1-score of 93.72\%, exceeding the mean F1-score of the five deployment-time baselines by 32.54 percentage points. On a challenging dataset of rug pull tokens without explicit code-level risk patterns, \name achieves an F1-score of 96.72\%, compared with an average F1-score of 34.89\% for competing methods. These results demonstrate the value of historical evidence recovery for deployment-time detection before target behavior becomes observable.

\end{abstract}



\maketitle

\section{Introduction}
\label{sec:intro}

\begin{figure}[tbp]
    \includegraphics[width=\linewidth]{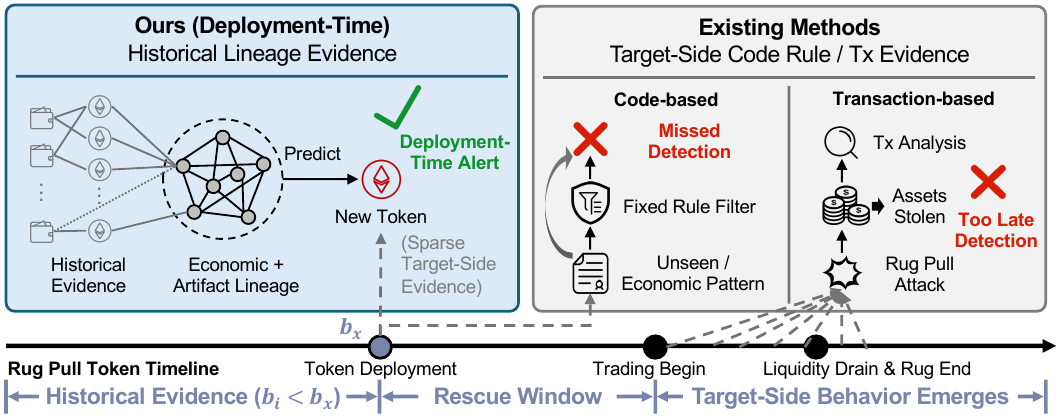}
\caption{Comparison of rug pull detection paradigms. Left: deployment-time detection with historical lineage evidence. Right: existing methods based on target-side code rules or transaction signals. Bottom: rug pull token timeline, where $b_i$ and $b_x$ denote block heights.}

    \Description{The left panel shows historical evidence feeding a deployment-time prediction. The right panel contrasts code rules and transaction analysis. The timeline marks deployment, the rescue window, trading, and the liquidity drain.}
    \label{fig:intro_motivation}
\end{figure}

Rug pulls are scams in which developers attract investment in a newly deployed token and then abandon the project after extracting investors' funds, leaving them with tokens that have lost their value or can no longer be traded. CertiK identified 48.14\% of the newly deployed Ethereum tokens it examined as rug pulls~\cite{certik2024chaos}. A separate study found that about 60\% of tokens on Ethereum and BSC had lifetimes of less than one day~\cite{cernera2023token}. Rug pulls can be executed through malicious contract logic, such as hidden minting and transfer restrictions, or through transaction-level economic actions, such as liquidity removal and large-scale token dumping. Many rug pulls follow the latter pattern and exhibit no explicit risk patterns in their contract code~\cite{certik2024chaos}. Since many rug pulls are completed shortly after deployment, effective prevention requires deployment-time risk assessment before investor interaction.

Existing rug pull detectors analyze target-side contract code~\cite{ma2023pied,zhou2024stop,lin2024crpwarner}, post-deployment transactions~\cite{mazorra2022not,xia2021trade}, or both~\cite{wu2026rphunter}, as shown in \figurename~\ref{fig:intro_motivation}. However, code-based methods rely on predefined risk patterns, limiting their generalizability and often missing rug pulls executed through transaction-level economic actions, whereas transaction-dependent methods rely on behavioral signals that become observable only after deployment.
Overall, existing methods leave a gap in deployment-time detection, particularly for rug pulls that lack explicit code-level risk patterns and become observable only through subsequent economic actions.

At deployment, the information available for the target token is sparse, consisting mainly of its code and deployment metadata. This creates a \textbf{temporal mismatch} between when detection is needed and when relevant evidence becomes available. Detecting such rug pulls requires transaction signals, but by the time these signals emerge, most attacks have been completed, making detection too late for effective prevention.
The central problem is therefore one of evidence availability: \textit{how can predictive signals be recovered before the target token develops observable behavior?}

Our key insight is that deployment-time detection can recover evidence from the historical lineages behind a token's creation, rather than waiting for the target token to generate its own behavior. Deploying and bootstrapping a token requires an account with prior funding to pay gas fees and support early liquidity operations, as well as contract code that defines the token's behavior. The funding requirement connects the token to prior economic activity, while the code requirement connects it to prior software artifacts. The remaining question is \textit{how to mine, organize, and use predictive evidence from large-scale on-chain history for deployment-time rug pull detection}.

Prior measurements show that token creation is highly concentrated and often follows a low-cost batch-deployment pattern, where one successful launch can offset many failed attempts~\cite{cernera2023token,huynh2025serial}. Our empirical study in \S\ref{sec:study} further shows substantial reuse among deployment-related entities, with funders reused more frequently than creators. These patterns motivate two complementary evidence sources. Economic lineage traces related EOAs to recover risk-related context from their historical deployments, since tokens repeatedly launched by related entities often reflect similar operational intent. Artifact lineage uses code similarity to connect the target with historical tokens that may have no direct transaction links to it, since reused implementations often preserve similar behavioral and risk characteristics.

We propose \name, a deployment-time framework for rug pull detection that makes predictions when a target token $T_{x}$ is deployed at block height $b_{x}$. \name gathers predictive evidence through two complementary historical lineage graphs. The Historical Economic Behavior Graph identifies externally owned accounts (EOAs) economically connected to the target and retrieves tokens previously deployed by these accounts. The Historical Token Fingerprint Graph retrieves previously deployed tokens with related code artifacts based on temporal locality and our bytecode-similarity algorithm for EVM-compatible fungible-token contracts. For the historical tokens retrieved through the two graphs, \name analyzes their subsequent liquidity trajectories and derives pseudo-label evidence indicating whether their observed outcomes are consistent with rug pull behavior. A lightweight fusion module then integrates the economic-lineage and code-lineage evidence to produce the final prediction.
To enforce the deployment-time constraint, \name uses only on-chain records observed before the target deployment ($b_i < b_x$), including transactions, execution traces, contracts, and liquidity events.

Experiments show that historical evidence enables accurate deployment-time prediction. \name achieves an F1-score of 93.72\%, exceeding the mean F1-score of the five deployment-time baselines by 32.54 percentage points. In a challenging setting of rug pull tokens without explicit code-level risk patterns, \name achieves an F1-score of 96.72\%, compared with 34.89\% on average for competing methods.
Timeliness is evaluated against each token's own deployment-to-event deadlines in \S\ref{sec:efficiency}.
In a real-world evaluation, \name screens 1,350 evaluable tokens deployed on April 1--7, 2025 and raises 1,046 alerts, 954 (91.20\%) of which subsequently satisfy our 365-day liquidity-collapse proxy (\S\ref{sec:real_world}).
These results show that historical lineage tracing can provide predictive evidence even when target-side signals are sparse.

Our contributions are summarized as follows:

\begin{itemize}
    \item We formulate deployment-time rug pull detection as prediction under sparse evidence and introduce historical lineage recovery as a means of obtaining predictive evidence before the target token generates observable behavioral signals.

    \item We develop \name, a dual-lineage evi\-dence-re\-covery framework that links each target to prior deployments \linebreak through funding relationships and reusable bytecode, propagates their observed liquidity outcomes through HEBG and HTFG, and fuses the resulting evidence under a strict block-level cutoff.

    \item Experiments show that \name achieves 93.72\% F1 overall and 96.72\% F1 on rug pull tokens without explicit code-level risk patterns. This confirms that historical lineage recovery enables accurate and timely deployment-time detection even under sparse target-side signals.
\end{itemize}

\section{Problem and Empirical Motivation}
\label{sec:preliminary}

\subsection{Problem Definition}
\label{sec:problem_def}

Fungible tokens are commonly implemented as smart contracts in decentralized finance (DeFi) ecosystems and typically follow standardized interfaces, such as ERC-20~\cite{EthereumOrgERC20} on Ethereum~\cite{etherscan} and BEP-20~\cite{BinanceAcademyBEP20} on BSC~\cite{bscscan}.
These interfaces define a fixed set of functions for token issuance, transfer, and balance management~\cite{EthereumOrgERC20,BinanceAcademyBEP20}.
Relevant on-chain activities, including contract deployments, transactions, token transfers, and liquidity events, are publicly recorded with block heights~\cite{ethereum_blocks}, allowing us to separate evidence observable at token deployment from evidence revealed only afterward.

Rug pulls are prevalent exit scams in DeFi. The attacker extracts value by abusing control over a token contract or its associated liquidity pool, leaving the issued token with little remaining value or liquidity.
Rug pulls can be broadly categorized into three types~\cite{certik_rugpull,cointelegraph_rugpull}. Code-level rug pulls embed malicious logic in the token contract, such as hidden minting, transfer restrictions, or ownership manipulation. Transaction-level rug pulls realize the attack through on-chain economic actions, such as liquidity removal, coordinated dumping, or abnormal trading behaviors, without necessarily exposing explicit malicious code. Hybrid rug pulls combine contract-level backdoors with transaction-level manipulation.

We define deployment-time rug pull detection as the task of predicting whether a target token $T_{x}$ will become a rug pull once it is deployed on-chain at block height $b_{x}$.
At prediction time, the detector can use the target token's deployment-time attributes $m_{x}$, such as bytecode and creation metadata, together with all on-chain records observed before the target deployment:
\begin{equation}
    \mathcal{R}_{<b_{x}}=\{r_i \mid b_i < b_{x}\},
\end{equation}
where $b_i$ denotes the block height of record $r_i$.
The detector learns a prediction function
\begin{equation}
    f(m_{x}, \mathcal{R}_{<b_{x}}) \rightarrow \hat{y}_{x},
\end{equation}
where $\hat{y}_{x}\in\{0,1\}$ indicates whether the target token is predicted as benign or a rug pull.
The ground-truth label $y_{x}$ is determined by the token's future outcome after $b_{x}$, but future records are used only for evaluation and are unavailable to the detector.
In particular, the detector cannot use the target token's later transfers, liquidity changes, swaps, holder evolution, or price movements.

\subsection{Empirical Study and Motivation}
\label{sec:study}

\begin{figure*}[t]
    \centering
    \subfloat[Rug pull token lifetime]{\includegraphics[width=0.197\linewidth]{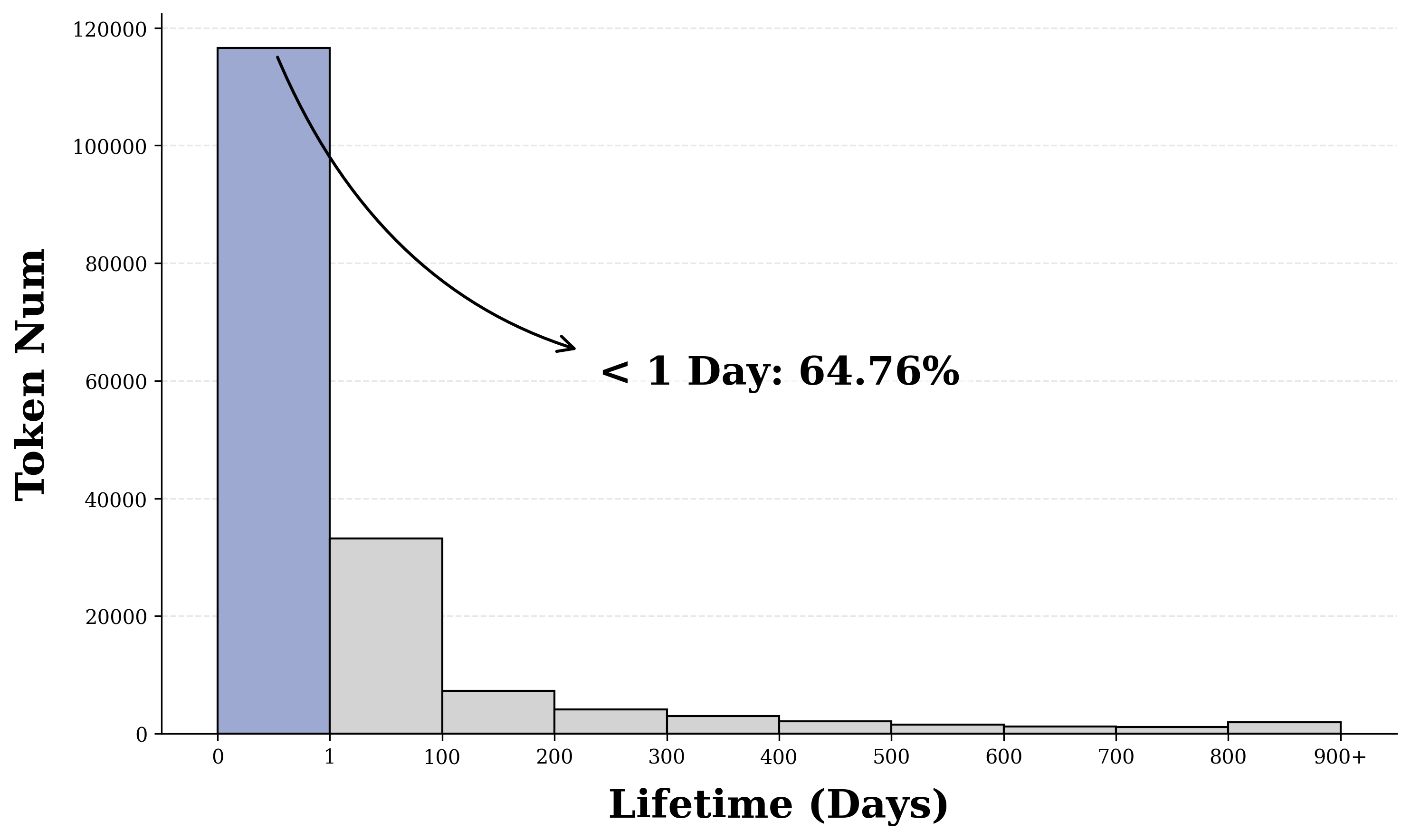}\label{fig:early_rugpull_lifespan}}\hspace{0.002\linewidth}\subfloat[Benign token lifetime]{\includegraphics[width=0.197\linewidth]{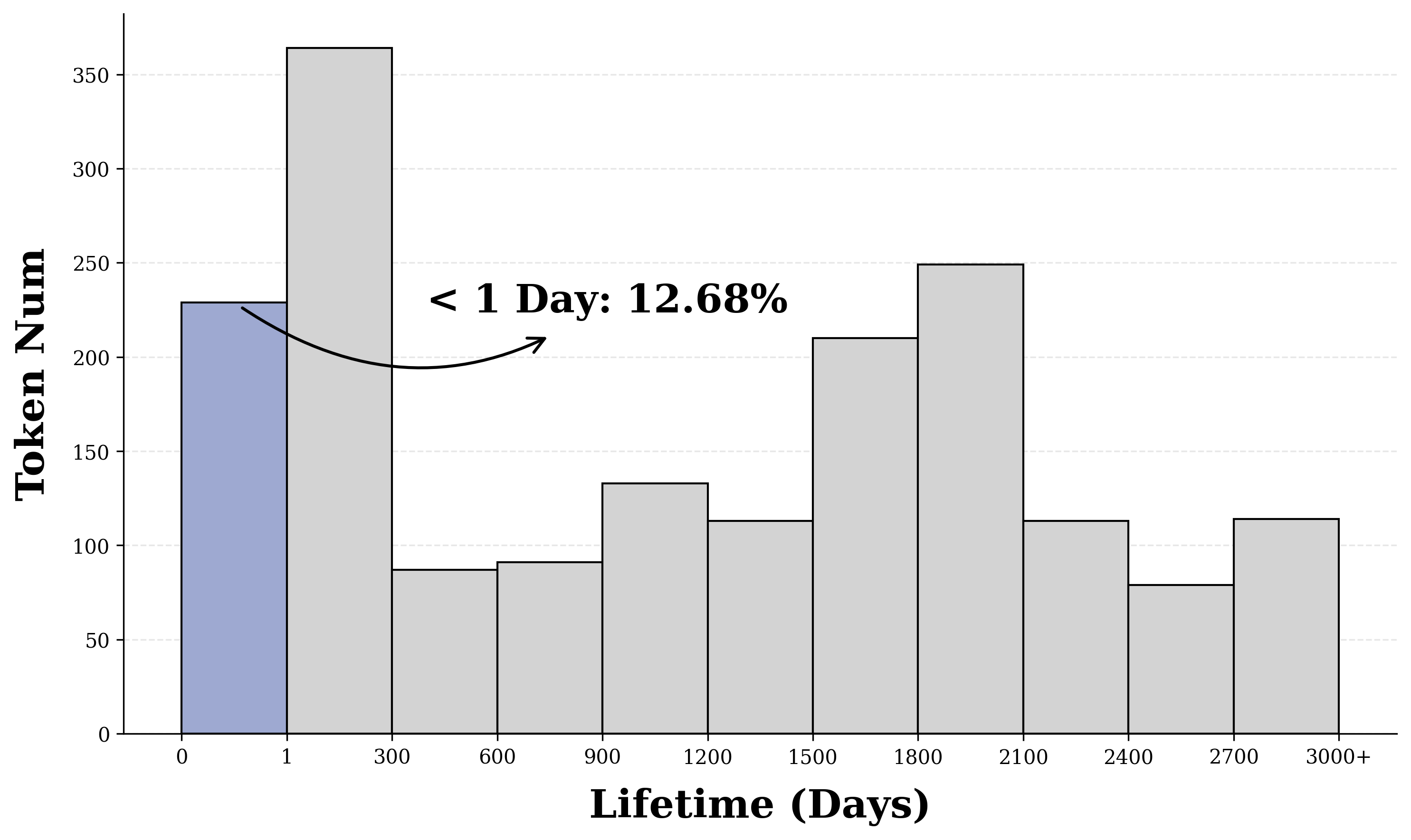}\label{fig:early_benign_lifespan}}\hspace{0.002\linewidth}\subfloat[Rug pull transfer counts]{\includegraphics[width=0.197\linewidth]{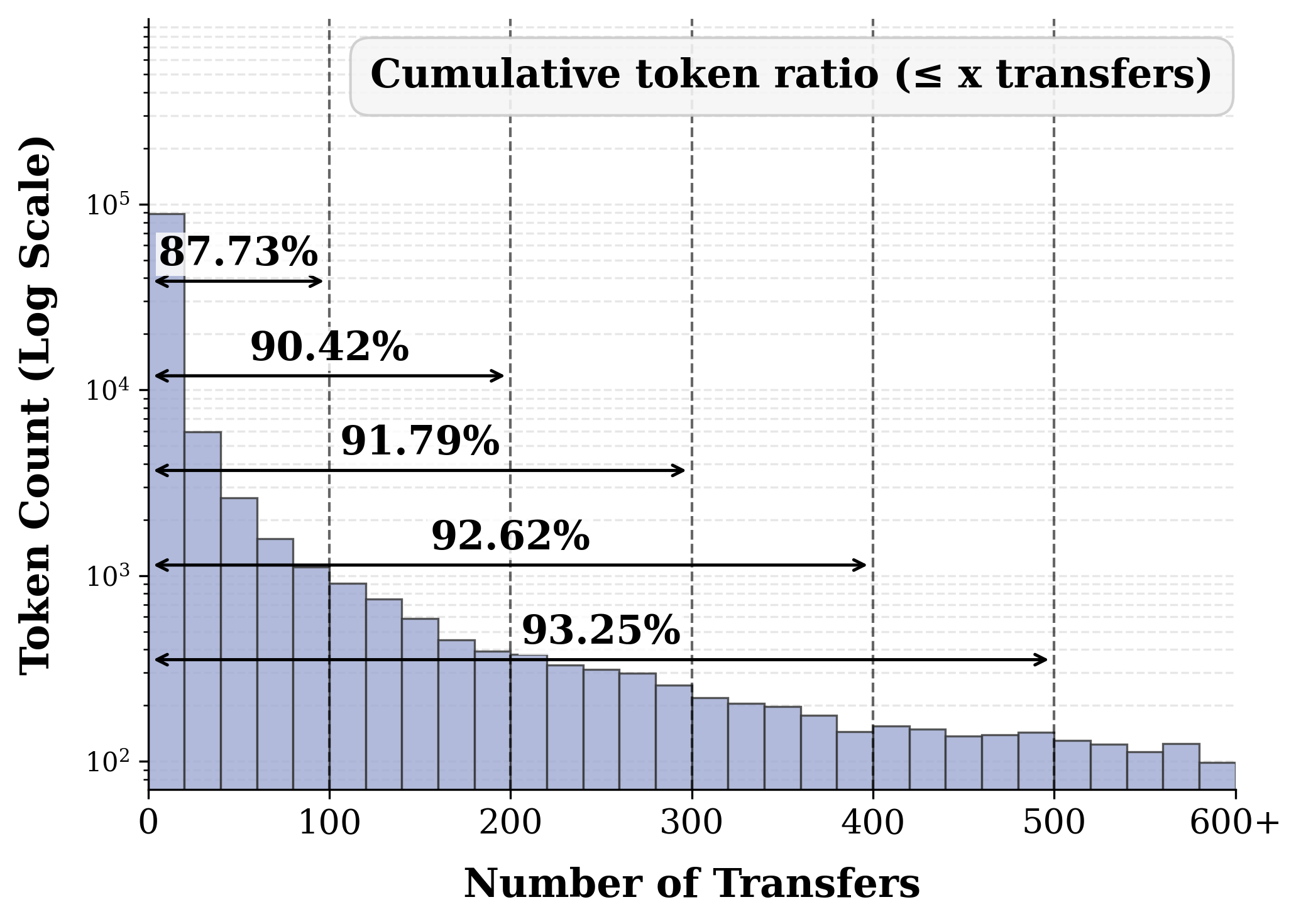}\label{fig:early_transfer_count}}\hspace{0.002\linewidth}\subfloat[Positive transfer intervals]{\includegraphics[width=0.197\linewidth]{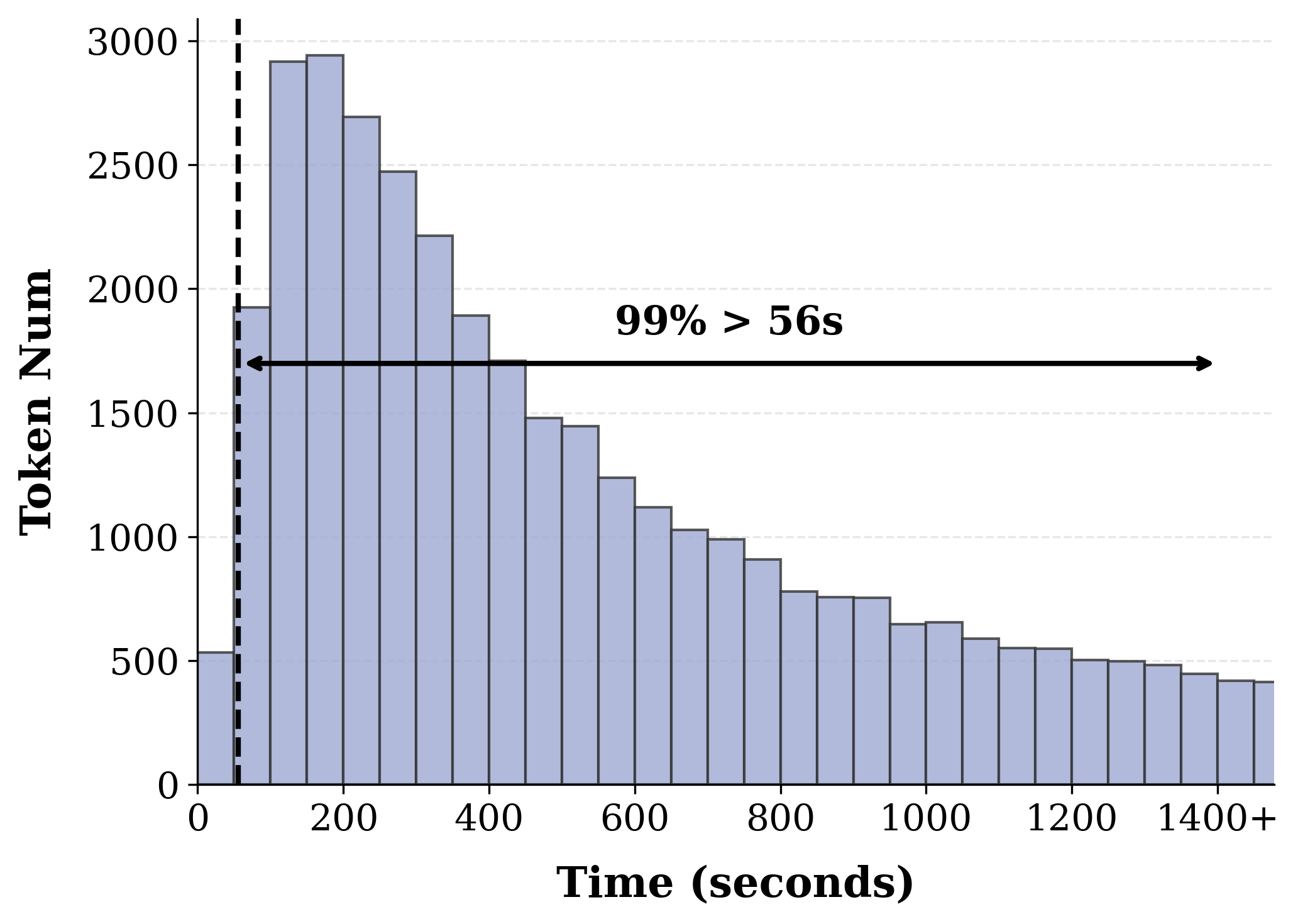}\label{fig:early_first_tx}}\hspace{0.002\linewidth}\subfloat[New vs. reused templates]{\includegraphics[width=0.197\linewidth]{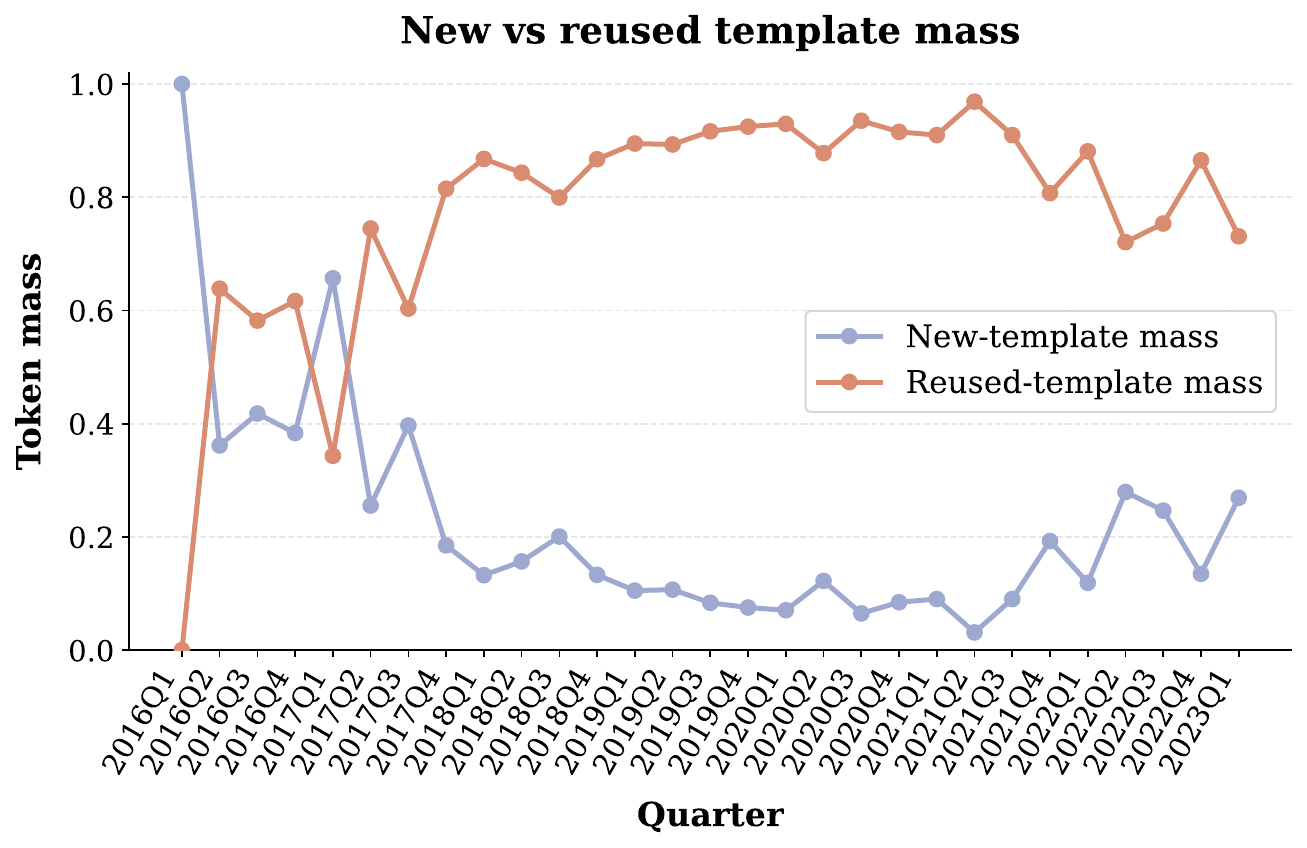}\label{fig:new_vs_reused_template_mass}}
    \caption{Empirical study of rug pull token lifecycles and historical template reuse. Panel (d) plots non-zero intervals from deployment to the first \texttt{Transfer}.}
    \Description{Five plots compare rug pull and benign token lifetimes, rug pull transfer counts, non-zero intervals from deployment to the first Transfer, and quarterly new versus reused rug pull code template mass.}
    \label{fig:empirical_study}
\end{figure*}

{\setlength{\emergencystretch}{2em}We conduct an empirical study to examine whether deployment-time rug pull detection is feasible when target-side behavioral evidence is sparse.
To obtain a comprehensive view of the Ethereum ecosystem, we use TokenScout~\cite{wu2024tokenscout}, a state-of-the-art \textbf{full-coverage dataset of all ERC-20 tokens} deployed on Ethereum from 2015 to Feb. 28, 2023, with manually curated labels.
Our study includes all 179,995 rug pull tokens and 1,806 benign tokens provided by TokenScout, without downsampling.
This class imbalance reflects the prevalence of fraudulent token deployments in the real world, consistent with prior observations~\cite{cernera2023token,huynh2025serial}.
We use this dataset only to characterize historical evidence availability and motivate our design. The results are shown in \figurename~\ref{fig:empirical_study}.\par}

\subsubsection{Observation 1: Target-Side Behavior Is Sparse.}
\label{sec:obs_sparse_target_behavior}

We first examine how much target-side evidence is available shortly after token deployment.
At the code level, only 45.57\% of rug pull tokens have publicly available source code, highlighting the need for bytecode-level analysis.
Among rug pull tokens, 64.76\% have lifetimes of less than one day (\figurename~\ref{fig:early_rugpull_lifespan}), compared with 12.68\% of benign tokens (\figurename~\ref{fig:early_benign_lifespan}). In total, 76.96\% of rug pull tokens have lifetimes of at most 30 days.
Transfer activity is also limited.
Among rug pull tokens with at least one recorded transfer event, 93.25\% have at most 500 transfers over their entire lifetime, and 87.73\% have at most 100 transfers (\figurename~\ref{fig:early_transfer_count}).
Methods that rely on post-deployment transfers~\cite{wu2024tokenscout,wu2026rphunter} may therefore have too little behavioral evidence to detect rapidly executed rug pulls in time.
Finally, \figurename~\ref{fig:early_first_tx} plots non-zero intervals from deployment to the first \texttt{Transfer}, excluding zero-delay events such as constructor minting.
Among these intervals, 99\% exceed 56 seconds, leaving a brief post-deployment screening window (\S\ref{sec:efficiency}).
This motivates deployment-time detection that does not wait for the target token to accumulate sufficient behavioral evidence.

\subsubsection{Observation 2: Economic Lineage Is Reused.}
\label{sec:obs_economic_lineage_reuse}

Deployment-related entities exhibit substantial reuse, especially on the funding side.
Among the 179,995 rug pull tokens, 59.39\% of creators (accounts that deploy token contracts) are reused across multiple deployments, while funders (accounts that provide initial funds to creators) show an even higher reuse rate of 76.96\%.
Moreover, among the 41,472 unique funders, 74.47\% interact with other funders within their first 1,000 transactions.
These reuse patterns are computed from direct one-hop relations and should be interpreted as a lower bound.
Tokens without one-hop reuse may still have historical connections beyond one hop, which are not captured by this statistic.
This motivates tracing funding-side economic lineage to recover historical context beyond direct entity reuse.

\subsubsection{Observation 3: Artifact Lineage Is Observable.}
\label{sec:obs_artifact_lineage}

Rug pull bytecode also exhibits substantial template reuse.
Using our bytecode similarity algorithm described in \S\ref{sec:bytecode_sim}, we group 179,995 labeled rug pull runtime bytecodes by exact fingerprints and near-duplicate similarity, using MinHash LSH~\cite{broder1997resemblance,indyk1998approximate} for candidate retrieval and Leiden clustering~\cite{traag2019louvain} for template discovery.
This process yields 10,373 exact fingerprint groups and 5,803 template clusters.
Template usage is highly concentrated: the top 10 clusters cover 65.83\% of analyzed contracts, and the top 20 clusters cover 76.07\%.
Meanwhile, template evolution follows a mixed pattern of short-lived small clusters and long-running large clusters.
As shown in \figurename~\ref{fig:new_vs_reused_template_mass}, reused templates dominate quarterly token volume, with an average reused-template mass of 77.77\%, while new templates continue to emerge.
These patterns show that many newly deployed rug pull tokens have code-level connections to prior deployments before they generate their own behavior.
Since benign tokens also widely reuse standard templates (\S\ref{sec:generalization}), template similarity alone cannot distinguish rug pulls from benign tokens. Instead, artifact lineage serves as a practical retrieval mechanism for recovering historical outcome evidence.

\subsubsection{Implications.}

The empirical study reveals a deployment-time evidence gap and two historical routes for narrowing it.
The short lifetimes and limited transfers of rug pull tokens show that target-side transaction evidence is often insufficient for prevention.
At the same time, funder reuse and bytecode template reuse show that newly deployed tokens are frequently connected to prior economic activity or prior software artifacts.
These findings motivate recovering predictive evidence from economic lineage and artifact lineage, which are modeled by HEBG and HTFG in \S\ref{sec:HEBG} and \S\ref{sec:HTFG}.

\section{Methodology}

\subsection{Overview}

\begin{figure}[tbp]
    \includegraphics[width=\linewidth]{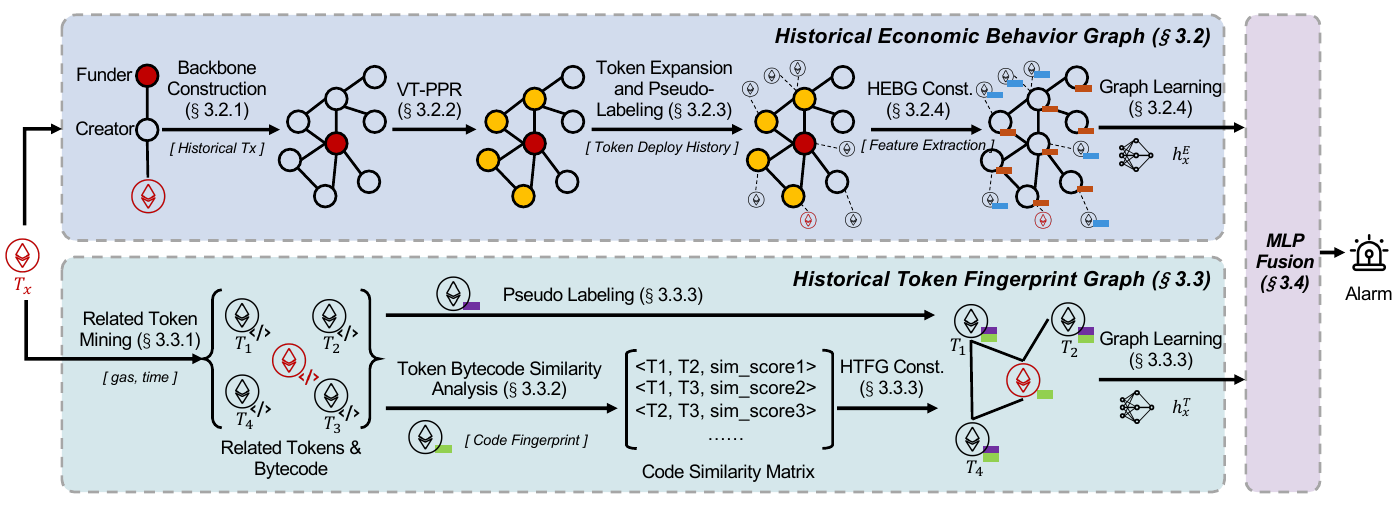}
    \caption{A high-level overview of \name.}
    \Description{The economic behavior branch traces the target token's funder and earlier transfers. The token fingerprint branch retrieves earlier deployments using code fingerprints and deployment conditions. A fusion model combines the two outputs into a risk prediction.}
    \label{fig:overview}
\end{figure}

\figurename~\ref{fig:overview} illustrates the architecture of \name.
Given a newly deployed target token $T_{x}$ at block height $b_{x}$, \name estimates its rug pull risk using the target token's deployment-time attributes and historical on-chain records available before $b_{x}$, without using any later behavior of $T_{x}$.
First, the Historical Economic Behavior Graph traces a funder-centered two-hop economic backbone, augments related addresses with pseudo-label evidence derived from their historically deployed tokens, and produces an economic-lineage representation $h_{x}^{E}$ for $T_{x}$.
Second, the Historical Token Fingerprint Graph retrieves earlier deployments with similar deployment conditions, connects tokens using bytecode fingerprints, and produces an artifact-lineage representation $h_{x}^{T}$ for $T_{x}$.
Finally, \name aggregates the two branch outputs through a lightweight late-fusion step to produce the final deployment-time prediction.

\subsection{Historical Economic Behavior Graph}
\label{sec:HEBG}

HEBG aims to reveal economic continuity behind seemingly independent rug pull deployments.
Its design is motivated by a structural constraint of token deployment that new deployments must inject on-chain capital to create token contracts and bootstrap liquidity, which leaves funding-side traces that can connect new deployments to historical behavior.
Motivated by the observation in \S\ref{sec:obs_economic_lineage_reuse}, we center economic tracing on the target funder $f_{x}$.
Starting from $f_{x}$, HEBG constructs a two-hop economic backbone and augments related addresses with pseudo-label evidence extracted from tokens they historically deployed.
This results in a heterogeneous graph over address and token nodes.
To maintain a high signal-to-noise ratio, HEBG strategically stops expansion at high-fan-in or high-fan-out service nodes.
A heterogeneous graph encoder then learns the economic-lineage representation $h_{x}^{E}$ for the target token $T_{x}$.

\subsubsection{Backbone Graph Construction}
\label{sec:hebg_backbone}

For each target token, we retrieve its deployment block, creator address, and funder address $f_{x}$. We define the funder as the sender of the earliest positive native-asset transfer to the creator before deployment, using ordinary transfers first and internal transfers only as a fallback, without balance attribution. Starting from $f_{x}$, HEBG expands the address backbone for at most two hops using bidirectional native-asset transfer events observed before token deployment. These events are extracted from execution traces and include both top-level transactions and internal calls. The first hop captures the $f_{x}$'s direct transfer counterparties, while the second hop captures the immediate economic context without allowing uncontrolled graph expansion. To balance coverage and efficiency, we retain at most \(N_1=1{,}000\) first-hop counterparties for $f_{x}$ and at most \(N_2=100\) second-hop counterparties for each expandable first-hop address. When the number of candidate counterparties exceeds the corresponding budget, we prioritize those associated with the most recent qualifying transfers before token deployment.

To reduce noise from widely shared infrastructure, HEBG stops expansion at service nodes, such as exchanges, routers, aggregators, and highly active automated accounts. It also conservatively treats contract accounts with a positive ordinary account nonce as boundaries for account-backbone expansion. These nodes are retained as terminal nodes to preserve fund-flow attribution but are not expanded further. This prevents common service infrastructure from connecting otherwise unrelated deployments and keeps the backbone focused on entities economically close to $f_{x}$. Service nodes are identified using lightweight, cutoff-aware heuristic rules summarized in \tablename~\ref{tab:service_node_rules}.

\begin{table*}[t]
    \small
    \centering
    \scriptsize
    \caption{Cutoff-aware service-node rules for HEBG graph termination.}
    \label{tab:service_node_rules}
    \begin{tabularx}{\linewidth}{llX}
        \toprule
        \textbf{Type}
         & \textbf{Identification Rule}
         & \textbf{Rationale for Termination}                                                                                                                                                                \\
        \midrule
        Public Infrastructure
         & $v \in \mathcal{V}_{public}$
         & Matches a fixed list of common public services, including DEX routers, exchange hot wallets, cross-chain bridges, DEX aggregators, NFT marketplaces, and protocol-level infrastructure contracts. \\
        \midrule
        Contract Boundary
         & $IsContract(v) \land Nonce_{<b_x}(v) > 0$
         & Uses the ordinary account nonce to conservatively stop account-backbone expansion at contract accounts, limiting recursive traversal through programmatic transfers. \\
        \midrule
        Automated EOAs
         & $IsEOA(v) \land Nonce_{<b_x}(v) > 5000$
         & High nonces characterize automated entities with extreme transaction frequencies, such as bots or hot wallets, which obscure specific economic lineage paths.                                     \\
        \midrule
        Aggregation Hub
         & $U_{50}(v) \ge 15 \land D_{50}(v) > 0.6$, or $I_{50}(v) \ge 50$
         & Identifies unlabeled service-like hubs with highly diverse or high-frequency incoming transfers, which naturally captures mixers, deposit addresses, and other aggregation services.              \\
        \bottomrule

    \end{tabularx}

    \begin{minipage}{\linewidth}
        \footnotesize
        \textbf{Note:} All statistics are computed before the target deployment block $b_x$. $\mathcal{V}_{public}$ is the fixed public-service address list. $U_{50}(v)$, $D_{50}(v)$, and $I_{50}(v)$ denote the unique incoming senders, sender-diversity ratio, and incoming transfers among the latest 50 pre-cutoff transactions, respectively. These rules only terminate graph expansion; terminal service nodes remain in the graph and are not treated as risky evidence.
    \end{minipage}
\end{table*}

\subsubsection{Value-Temporal Personalized PageRank}

The bounded two-hop backbone may still contain many addresses, and querying the complete deployment history of every address is unnecessarily expensive.
To efficiently identify key entities, we develop a value-temporal personalized PageRank (VT-PPR) procedure with $f_{x}$ as the personalization node.
By personalizing propagation at $f_{x}$, VT-PPR prioritizes addresses that are economically close to $f_{x}$ rather than globally central in the backbone, thereby selecting more informative nodes for historical economic-lineage tracing.

Since the backbone graph is a multigraph, the same pair of addresses may be connected by multiple transfer events.
We first assign a weight to each transfer event by considering both its temporal proximity to the target deployment and its transferred amount, and then aggregate parallel events into a single weighted directed edge.
For a transfer event $e$ from source address $i$ to destination address $j$, we define
\begin{equation}
    w_e =
    \exp\left(-\frac{\Delta t_e}{\tau}\right)
    \log\left(1+\frac{a_e}{10^{d}}\right),
\end{equation}
where $\Delta t_e$ denotes the time distance between event $e$ and the target deployment, $a_e$ is the transferred native-asset amount in wei, $\tau=30$ days is a practical decay scale covering recent days-to-weeks funding preparation, and $d$ denotes the decimal precision of the native asset (e.g., $d=18$ for ETH).
For each address pair $(i,j)$, we set the aggregated edge weight as
$W_{ij}=\sum_{e:i\rightarrow j}w_e$.

The aggregated weights define a weighted directed graph for VT-PPR, with explicit reverse edges enabling propagation from $f_x$ to upstream funding sources.
We normalize the outgoing edge weights of each address to obtain a transition probability:
\begin{equation}
    P_{ij}=\frac{W_{ij}}{\sum_{k\in \mathcal{N}^{+}(i)} W_{ik}},
\end{equation}
where $\mathcal{N}^{+}(i)$ denotes the outgoing neighbors of address $i$, and $P_{ij}$ is the probability of moving from $i$ to $j$.

VT-PPR performs a weighted personalized random walk rooted at $f_{x}$.
Following the standard PageRank/PPR setting~\cite{page1999pagerank,jeh2003scaling}, we set the damping factor to $\alpha=0.85$.
At each step, the walk follows the weighted transfer graph with probability $\alpha$ and restarts from $f_{x}$ with probability $1-\alpha$.
For addresses with no outgoing edges, their probability mass is also redirected to $f_{x}$.
The resulting score measures how economically relevant an address is to the local economic context of $f_{x}$.
Finally, addresses are ranked in descending order according to their scores, and the selection process continues until the cumulative score of the selected addresses $\mathcal{N}_{VT\text{-}PPR}$ exceeds 80\% of the total scores across all nodes.

\subsubsection{Historical Token Expansion and Pseudo-Labeling}
\label{sec:hebg_pseudo_labeling}

For each address in $\mathcal{N}_{VT\text{-}PPR}$, along with the target creator and funder, we examine contract-creation records preceding deployment of the target token. A deployed contract is considered a historical token candidate if it passes basic validity checks and exposes an EVM-compatible fungible-token interface. For each candidate, we derive pseudo-label evidence from observable outcomes before $b_{x}$.

Since both code- and transaction-driven rug pulls ultimately drain pool funds, we use liquidity collapse as a unified outcome proxy for historical candidates.
For each candidate, we select the first matched V2-compatible pool (e.g., Uniswap/SushiSwap V2, PancakeSwap V2) and reconstruct its reserve trajectory from transaction-ordered \texttt{Sync} events strictly before $b_x$.
Following the near-total withdrawal criterion~\cite{cernera2023token}, we measure liquidity by the reserve product $k=\mathrm{reserve}_0\cdot\mathrm{reserve}_1$ and assign \texttt{observed\_rug} when $k$ drops by $\ge 99\%$ from its pre-cutoff peak $k_{\max}$.
Conversely, an absence of collapse does not immediately imply benignity, as recently deployed tokens may simply not have rugged yet.
Because most rug pull tokens have lifetimes of at most 30 days (\S\ref{sec:study}), we assign a negative pseudo-label (\texttt{mature\_nonrug}) only when a candidate has survived at least 30 days before $b_x$ with complete \texttt{Sync} logs, nontrivial peak reserves ($k_{\max}\ge 10^{10}$), and $<\!99\%$ reserve-product drawdown; otherwise, it remains \texttt{censored} (label mask $0$).
These historical outcomes are attached solely to candidate nodes as contextual features rather than to $T_x$, while classifier training uses the ground-truth target labels (\S\ref{sec:dataset}).

\subsubsection{HEBG Construction and Learning}

We model HEBG as a directed heterogeneous graph with two node types: \texttt{Account} and \texttt{Token}. \texttt{Account} nodes represent non-token accounts in the economic backbone, including EOAs and contract accounts such as service entities. \texttt{Token} nodes represent the target token and historical token contracts. HEBG augments the two-hop account backbone constructed in \S\ref{sec:hebg_backbone} with the historical tokens identified for $\mathcal{N}_{VT\text{-}PPR}$. The schema comprises six canonical relation types. \texttt{funds} and \texttt{funded\_by} denote the forward and reverse directions of the primary funding transfer between accounts. \texttt{transfers\_to} and \texttt{receives\_from} denote other native-asset transfers and their reverses. \texttt{creates} and \texttt{created\_by} denote token creation and its reverse between account and token nodes.

Account and token nodes use separate feature spaces. Each account is represented by 35 features describing graph topology and account role, cutoff-valid activity, and historical deployment behavior. Each token is represented by 42 features describing deployment and identity, transfer activity and lifecycle, and liquidity and outcome evidence. Table~\ref{tab:hebg_features} lists the fields. Historical features use only records before $b_x$; the target retains its deployment attributes, while its post-deployment activity, lifecycle, and outcome features are masked.

\begin{table*}[t]
    \small
    \centering
    \caption{HEBG node features.}
    \label{tab:hebg_features}
    \footnotesize
    \setlength{\tabcolsep}{4pt}
    \renewcommand{\arraystretch}{1.15}
    \begin{tabularx}{\linewidth}{
            p{0.11\linewidth}
            p{0.17\linewidth}
            X
        }
        \toprule
        \textbf{Entity}
         & \textbf{Feature group}
         & \textbf{Included fields}                                            \\
        \midrule

        \multirow[c]{3}{\linewidth}{ACCOUNT (35D)\par
        }
         & Topology and role (16D)
         & Hop distance; funder, target-creator, hop-1, and hop-2 indicators;
        service indicator and five service subtype indicators;
        contract-at-cutoff indicator and availability mask;
        PPR score, normalized rank, and selection indicator                    \\

         & Cutoff-valid activity (10D)
         & Relation-specific in- and out-degrees; number of unique
        counterparties; native-asset incoming and outgoing event counts;
        incoming and outgoing amounts; latest-activity recency; nonce and
        nonce-availability mask                                                \\

         & Historical deployments (9D)
         & Created-contract count and availability mask; historical-token
        count; observed-rug and mature-nonrug counts; smoothed historical
        rug ratio; mean observed lifetime; short-lived-token count; and
        token-history query mask                                               \\

        \midrule

        \multirow[c]{3}{\linewidth}{TOKEN (42D)\par
        }
         & Identity and creation (15D)
         & Target-token indicator; creator PPR score; creator hop distance and
        availability mask; deployment age; deployment gas usage and mask;
        gas price and mask; scaled decimals and mask; total supply at the
        cutoff; bytecode size; metadata-query mask; and creation-metadata
        mask                                                                   \\

         & Activity and lifecycle (15D)
         & Transfer-event and unique-participant counts; delay to the first
        transfer and mask; recency of the last activity and mask; observed
        lifetime and mask; active-day count; transfer counts within one hour
        and 24 hours and their observation masks; maximum same-block transfer
        count; and transfer-activity mask                                      \\

         & Liquidity and outcome (12D)
         & Pair-found indicator; pair age and mask; \texttt{Sync}-event count;
        peak reserve product; maximum liquidity drawdown;
        \texttt{rug\_label\_99} and its validity mask; observed-rug,
        mature-nonrug, and censored-state indicators; and liquidity-query
        mask                                                                   \\

        \bottomrule
    \end{tabularx}

    \begin{minipage}{\linewidth}
        \footnotesize
        \textbf{Note:} Count, amount, and duration features (after converting raw values into standard units such as ETH/BNB, hours, or days) are log-scaled via $\log(1+x)$, and ratio features are clipped to $[0,1]$. All continuous features are then standardized using training-split statistics only, while binary indicators and availability masks remain in $\{0,1\}$.
    \end{minipage}

\end{table*}

We encode HEBG with a three-layer relation-aware graph convolutional network~\cite{schlichtkrull2018modeling}. Type-specific input projections map account and token features to a shared 64-dimensional space. Each layer aggregates relation-specific neighbor messages and applies a residual update, normalization, and dropout. The final state of the target-token node, $h_{x}^{E}$, serves as the economic-lineage representation. A two-layer MLP is trained with cross-entropy on the target-token label, while account and historical-token nodes serve only as contextual evidence.

\subsection{Historical Token Fingerprint Graph}
\label{sec:HTFG}

HEBG recovers historical context from fund flows, while such evidence may be obscured when sophisticated attackers rotate deployment addresses, route funds through exchanges, or use mixers. As observed in \S~\ref{sec:obs_artifact_lineage}, attackers often reuse or slightly modify contract templates when issuing a series of short-lived tokens. We construct a Historical Token Fingerprint Graph to link a target token with similar historical tokens through reusable bytecode artifacts and propagate their security-risk evidence to the target.
Given a target token $T_{x}$, HTFG first mines historical candidate tokens with similar deployment conditions. We then develop a bytecode-similarity algorithm for EVM-compatible fungible-token contracts and use it to connect highly similar tokens in a homogeneous graph, where nodes represent tokens. Finally, we assign pseudo-labels to the historical candidates and propagate their risks over the graph to estimate the risk of $T_{x}$.

\subsubsection{Related Token Mining}
\label{sec:htfg_related_token_mining}
Tokens instantiated from the same or closely related templates are often deployed within a short time span~\cite{huynh2025serial} and exhibit similar deployment gas consumption. We therefore use deployment time and deployment gas as low-cost filters before bytecode-level matching. Let $t_{x}$ and $g_{x}$ denote the deployment timestamp and deployment gas of the target token $T_{x}$. The historical candidate set is defined as:
\begin{equation}
    \mathcal{C}_{x}=\left\{T_i\mid t_{x}-\Delta_t\leq t_i<t_{x},\;\frac{|g_i-g_{x}|}{g_{x}}\leq\Delta_g\right\}.
    \label{eq:htfg_candidate_set}
\end{equation}
We instantiate $\mathcal{C}_{x}$ from historical contract-creation transactions and retain only contracts that pass basic validity checks and expose fungible-token-compatible interfaces.

By default, we set $\Delta_t=3$ days and $\Delta_g=0.1$. As shown in \S\ref{sec:obs_sparse_target_behavior}, most rug pull tokens have lifetimes of less than 24 hours, so a three-day window captures short deployment bursts common in repeated token issuance while the gas constraint filters contracts with substantially different construction logic.

\subsubsection{Token Bytecode Similarity Analysis}
\label{sec:bytecode_sim}

Deployment time and gas identify only coarse candidates. Direct bytecode comparison of EVM-compatible fungible-token contracts is ineffective for two reasons. (1) \textit{Standard-function redundancy}. Standard interface functions occupy a substantial portion of each contract and inflate similarity scores. (2) \textit{Compilation variability}. Compiler versions and optimization settings can produce different bytecode from identical source code, so exact bytecode matching is too brittle. We therefore identify and remove standard interface functions~\cite{EthereumOrgERC20,BinanceAcademyBEP20} in \tablename~\ref{tab:erc20_selectors} before comparing non-standard, state-relevant logic.

As shown in Algorithm~\ref{alg:bytecode_sim}, the procedure has three phases.
In \textbf{Phase~1}, we remove trailing metadata hashes, such as Swarm or IPFS metadata, and disassemble the hexadecimal runtime bytecode into a program-counter-annotated opcode sequence.
In \textbf{Phase~2}, we recover function segments from \texttt{PUSH4} selectors and their \texttt{JUMPDEST} targets, discarding only segments with exclusively standard selectors. Each remaining block is split at \texttt{JUMPDEST}, normalized by mapping \texttt{PUSH0--PUSH32} to \texttt{PUSH\_N}, and reduced to \texttt{PUSH\_N} plus the core opcodes in \tablename~\ref{tab:opcodes}; blocks without a core opcode are discarded. From each valid block, we collect unique contiguous 4-, 3-, and 2-grams as separate contract-level fingerprint sets. An $n$-gram is a sequence of $n$ adjacent opcodes and never crosses function or \texttt{JUMPDEST} boundaries.
In \textbf{Phase~3}, we select the largest order $n_{ij}\in\{4,3,2\}$ for which both fingerprint sets are non-empty; otherwise, the pair is unavailable. Its bytecode similarity is the Jaccard index~\cite{enwiki:1269384512}:
\begin{equation} s_{ij}=\operatorname{Sim}(T_i,T_j)=\frac{|\mathcal{H}^{(n_{ij})}_i\cap\mathcal{H}^{(n_{ij})}_j|}{|\mathcal{H}^{(n_{ij})}_i\cup\mathcal{H}^{(n_{ij})}_j|}. \label{eq:sim_between_tokens} \end{equation}
We choose the order only when both fingerprint sets are non-empty, regardless of whether they share any $n$-grams. Thus, if both tokens have 4-gram fingerprints but none overlap, their similarity is zero and the comparison does not fall back to 3-grams.

\begin{table}[t]
    \small
    \centering
    \caption{Standard fungible-token interface selectors $\mathcal{S}_{std}$ removed before fingerprint extraction.}
    \label{tab:erc20_selectors}
    \begin{tabular}{ll|ll}
        \toprule
        \textbf{Selector} & \textbf{Function} & \textbf{Selector} & \textbf{Function} \\
        \midrule
        0xa9059cbb        & transfer          & 0x23b872dd        & transferFrom      \\
        0x095ea7b3        & approve           & 0xdd62ed3e        & allowance         \\
        0x70a08231        & balanceOf         & 0x18160ddd        & totalSupply       \\
        0x313ce567        & decimals          & 0x06fdde03        & name              \\
        0x95d89b41        & symbol            &                   &                   \\
        \bottomrule
    \end{tabular}
\end{table}

\begin{table}[t]
    \small
    \centering
    \caption{Core opcodes $\mathcal{O}_{core}$ used for bytecode fingerprinting.}
    \label{tab:opcodes}
    \begin{tabularx}{\linewidth}{lX}
        \toprule
        \textbf{Category}  & \textbf{Opcodes}                                      \\
        \midrule
        State and creation & \texttt{SSTORE, SLOAD, CREATE, CREATE2, SELFDESTRUCT} \\
        External calls     & \texttt{CALL, DELEGATECALL, STATICCALL}               \\
        Event logs         & \texttt{LOG0, LOG1, LOG2, LOG3, LOG4}                 \\
        Exceptions         & \texttt{REVERT}                                       \\
        \bottomrule
    \end{tabularx}
\end{table}

\begin{algorithm}[t]
    \small
    \caption{Fungible-Token Bytecode Similarity}
    \label{alg:bytecode_sim}
    \label{alg:adaptive-ngram}
    \begin{algorithmic}[1]
        \REQUIRE Runtime bytecodes $x_A,x_B$, selector set $\mathcal{S}_{std}$, and core opcodes $\mathcal{O}_{core}$
        \ENSURE Bytecode similarity $s_{AB}\in[0,1]$, or $\bot$ (unavailable)

        \COMMENT{Phase 1: Preprocessing and Disassembly}
        \FOR{each input token $X\in\{A,B\}$}
        \STATE $\mathcal{I}_X\gets\texttt{disassemble}(\texttt{remove\_metadata}(\texttt{normalize\_hex}(x_X)))$ \label{ln:preprocess}
        \ENDFOR

        \COMMENT{Phase 2: Function Segmentation and N-gram Extraction}
        \FOR{each input token $X\in\{A,B\}$}
        \STATE $\mathcal{H}_X^{(4)},\mathcal{H}_X^{(3)},\mathcal{H}_X^{(2)}\gets\emptyset$
        \FOR{each non-standard function segment $f$ recovered from $\mathcal{I}_X$}
        \FOR{each \texttt{JUMPDEST}-delimited block $b$ in $f$}
        \STATE $seq\gets\Pi_{\mathcal{O}_{core}\cup\{\texttt{PUSH\_N}\}}(\texttt{normalize\_push}(b))$ \label{ln:projection}
        \IF{$seq\cap\mathcal{O}_{core}\neq\emptyset$}
        \FOR{each $n\in\{4,3,2\}$ with $|seq|\geq n$}
        \STATE $\mathcal{H}_X^{(n)}\gets\mathcal{H}_X^{(n)}\cup\texttt{ngrams}(seq,n)$ \label{ln:ngrams}
        \ENDFOR
        \ENDIF
        \ENDFOR
        \ENDFOR
        \ENDFOR

        \COMMENT{Phase 3: Adaptive Similarity}
        \STATE $\mathcal{N}_{AB}\gets\{n\in\{4,3,2\}\mid\mathcal{H}_A^{(n)}\neq\emptyset\land\mathcal{H}_B^{(n)}\neq\emptyset\}$
        \STATE \textbf{if} $\mathcal{N}_{AB}=\emptyset$ \textbf{then return} $\bot$
        \STATE $n_{AB}\gets\max\mathcal{N}_{AB}$ \label{ln:select}
        \RETURN $\operatorname{jaccard}(\mathcal{H}_A^{(n_{AB})},\mathcal{H}_B^{(n_{AB})})$ \label{ln:jaccard}
    \end{algorithmic}
\end{algorithm}

\subsubsection{HTFG Construction and Learning}
\label{sec:HTFG_construct}

HTFG is a homogeneous token-similarity graph constructed from the target token $T_{x}$ and a historical candidate pool $\mathcal{C}_{x}$. We compute Eq.~\ref{eq:sim_between_tokens} for every unordered pair in $\{T_{x}\}\cup\mathcal{C}_{x}$, retain pairs with $s_{ij}>0.7$, and use $s_{ij}$ as the edge weight. If the target is isolated after thresholding, we retain up to five valid target-incident pairs with the highest similarities; if none exists, HTFG becomes a target-only graph.

After constructing the graph, we attach cutoff-valid liquidity-collapse evidence only to historical nodes, treating candidates without observed collapse as censored within the short retrieval window. The target is never pseudo-labeled, and all of its historical-outcome and post-deployment evidence features are masked to zero. Each node has a 101-dimensional feature vector combining bytecode, deployment, similarity, topology, and historical-evidence features, as detailed in Table~\ref{tab:htfg_features}. HTFG node inputs do not include explicit chain-identity indicators.

\begin{table*}[t]
    \small
    \centering
    \caption{HTFG node features.}
    \label{tab:htfg_features}
    \footnotesize
    \begin{tabularx}{\linewidth}{l c X}
        \toprule
        \textbf{Group}          & \textbf{Dim.} & \textbf{Information encoded}                                                                                                                                                                  \\
        \midrule
        Fingerprint             & 64            & Signed, $\ell_2$-normalized feature hash of the adaptive 4/3/2-gram fingerprint                                                                                                               \\
        Bytecode                & 8             & Code size, fingerprint count, validity, low-information, proxy, metadata, and entropy indicators                                                                                              \\
        Similarity and topology & 12            & Incident similarity moments, exact-clone indicator, degree, weighted degree, component size, and template count                                                                               \\
        Deployment              & 4             & Deployment gas and validity mask, and age before the target                                                                                                                                    \\
        Historical evidence     & 13            & rug pull pseudo-label and mask, censoring and pair-status masks, query and observation completeness, event count, observation age, liquidity drawdown, and minimum-peak-liquidity eligibility \\
        \midrule
        \textbf{Total}          & \textbf{101}  &                                                                                                                                                                                               \\
        \bottomrule
    \end{tabularx}
\end{table*}

{\setlength{\emergencystretch}{3em}We encode HTFG using a two-layer weighted graph-convolutional network shared by all token nodes. Each layer aggregates similarity-weighted messages and updates the node representations through a residual connection. The resulting target representation $h_x^T$ is used for both rug pull classification and subsequent branch fusion. The encoder is trained using label-smoothed cross-entropy augmented with a supervised contrastive objective.\par}

\subsection{Lightweight MLP Fusion}
\label{sec:fusion}

HEBG and HTFG capture complementary historical evidence from economic and artifact lineages, respectively. We train the two branches independently and freeze their parameters before fusion. Fusion training uses in-sample representations from branches fitted on the same training split. For each target token, the fusion module projects the representations produced by the two branches and concatenates them with the branch probabilities, binary status indicators, evidence-quality features, and deployment metadata. A lightweight MLP maps the resulting feature vector to the final rug pull probability.

For an unavailable branch, we mask its representation, probability, and evidence-quality features to zero, with binary indicators recording branch availability.
When neither branch is available, \name assigns a default risk score of $0.5$.
By default, we classify targets with scores $\ge 0.5$ as rug pulls and the remaining targets as benign.
The feature normalizer and fusion MLP are fitted only on the training split, and the final checkpoint is selected according to the validation loss.

\section{Experiments}

\subsection{Experimental Setup}

\subsubsection{Datasets}
\label{sec:dataset}

We evaluate \name on two benchmarks.
$\mathcal{D}_{1}$ combines real-world rug pull incidents curated by Sun et al.~\cite{sun2025sok} with benign tokens from RPHunter~\cite{wu2026rphunter}.
After removing 10 contracts with conflicting labels across the two sources, $\mathcal{D}_{1}$ contains 2,381 rug pull and 1,665 benign tokens.
To evaluate rug pulls without annotated code-level risks, $\mathcal{D}_{2}$ merges transaction-level cases from Sun et al.~\cite{sun2025sok} with RPHunter rug pulls carrying none of its code-risk tags (\emph{Sale Restrict}, \emph{Variable Manipulation}, or \emph{Balance Tamper})~\cite{wu2026rphunter}.
This yields 226 unique rug pull tokens (22 overlapping $\mathcal{D}_{1}$) paired with the same 1,665 benign tokens, with both benchmarks spanning Ethereum and BSC.

Although smaller than the TokenScout corpus used in \S\ref{sec:study} (179,995 rug pull tokens), $\mathcal{D}_{1}$ and $\mathcal{D}_{2}$ provide incident-grounded labels suited for supervised evaluation.
In contrast, TokenScout labels were constructed through heuristic-assisted expert auditing and may still contain labeling noise, as acknowledged by its authors~\cite{wu2024tokenscout}.
We therefore use TokenScout only for aggregate empirical characterization rather than supervised evaluation.

\subsubsection{Implementation and Evaluation Protocol}
\label{sec:implementation}

We deploy local Ethereum and BSC full nodes based on Erigon~\cite{erigon:github,bscerigon:github}, enabling local RPC access to historical on-chain data. In addition, we maintain an indexed MongoDB backend that continuously scans synchronized blocks, stores transaction records, and provides efficient query interfaces for graph construction. Experiments are run on a 64-core CPU server with eight RTX 4090 GPUs. MongoDB runs on a separate server with 96 logical CPUs; hosted archive-RPC services such as QuickNode~\cite{quicknode_archive_2026} can replace self-hosted full-node access.
To prevent temporal leakage, we use deployment-ordered training, validation, and test splits for each dataset, with a target ratio of 6:2:2. Within each dataset, we apply identical temporal boundaries across both chains and classes to ensure consistent chronological separation under a unified evaluation protocol. In UTC, $\mathcal{D}_{1}$ spans 2016-04-30 to 2024-12-21, with training and validation ending on 2021-06-07 and 2022-04-01, respectively; $\mathcal{D}_{2}$ spans 2016-04-30 to 2024-11-05, with the corresponding boundaries on 2020-11-04 and 2021-07-28. For \name and the learning-based baseline, we train and evaluate three random seeds with training-only oversampling and report averaged results. Non-learning baselines are evaluated on the same test splits to ensure fair comparison.

\subsubsection{Baseline and Metric}
\label{sec:baselines}

We compare \name with representative methods that are applicable at deployment time. These include rule-based detectors~\cite{ma2023pied,zhou2024stop,lin2024crpwarner}, the rule-guided, GNN-based code-only branch of the hybrid detector RPHunter~\cite{wu2026rphunter}, and the representative industrial risk-detection system GoPlus~\cite{goplus2024}.
We do not compare with post-deployment behavior-based methods such as TokenScout~\cite{wu2024tokenscout}. These methods rely on target-token transfers and often become applicable only after many rug pulls have already unfolded, as shown in \S\ref{sec:obs_sparse_target_behavior}.
We evaluate all methods using classification metrics including Accuracy, Precision, Recall, F1-score, false positive rate (FPR) and false negative rate (FNR).
In our main effectiveness comparison, we also report PR-AUC~\cite{davis2006relationship} for models with continuous scores.

\subsection{Effectiveness}
\label{sec:effectiveness}

\tablename~\ref{tab:effectiveness} compares \name with five baselines on $\mathcal{D}_{1}$ and $\mathcal{D}_{2}$.
Here RPHunter-Code denotes the deployment-time code branch of RPHunter~\cite{wu2026rphunter}, while GoPlus~\cite{goplus2024} is queried via its commercial API and may include post-incident blacklist updates.

\subsubsection{Overall Effectiveness.}
On $\mathcal{D}_{1}$, \name achieves the best overall results with 0.9029 accuracy, 0.9303 recall, 0.9372 F1-score, and 0.9893 PR-AUC, exceeding the average F1-score of the five baselines by 32.54 percentage points.
Rule-based detectors and GoPlus miss a large fraction of attacks due to fixed rules and static heuristics, with Pied-Piper recalling only 0.1791 of rug pulls and GoPlus reaching 0.4976 recall.
RPHunter-Code obtains 0.8933 F1 from contract code representations, yet still leaves an FNR of 0.1907.
By incorporating historical economic and artifact lineages, \name outperforms RPHunter-Code by 4.39 F1 percentage points, improves PR-AUC from 0.9696 to 0.9893, and lowers the FNR to 0.0697.

\begin{table}[t]
  \small
  \centering
  \caption{Effectiveness on $\mathcal{D}_{1}$ and $\mathcal{D}_{2}$.}
  \label{tab:effectiveness}
  \setlength{\tabcolsep}{2pt}
  \resizebox{\columnwidth}{!}{\begin{tabular}{@{}llccccccc@{}}
      \toprule
      Dataset                            & Method                              & Acc             & Prec            & Recall          & F1              & FPR             & FNR             & PR-AUC          \\
      \midrule
      \multirow{6}{*}{$\mathcal{D}_{1}$} & Pied-Piper~\cite{ma2023pied}        & 0.3605          & \textbf{1.0000} & 0.1791          & 0.3038          & \textbf{0.0000} & 0.8209          & --              \\
                                         & Zhou et al.~\cite{zhou2024stop}     & 0.3679          & 0.6499          & 0.4089          & 0.5019          & 0.7765          & 0.5911          & --              \\
                                         & CRPWarner~\cite{lin2024crpwarner}   & 0.5568          & 0.7437          & 0.6577          & 0.6981          & 0.7989          & 0.3423          & --              \\
                                         & RPHunter-Code~\cite{wu2026rphunter} & 0.8506          & 0.9987          & 0.8093          & 0.8933          & 0.0037          & 0.1907          & 0.9696          \\
                                         & GoPlus~\cite{goplus2024}            & 0.6037          & 0.9874          & 0.4976          & 0.6617          & 0.0223          & 0.5024          & --              \\
                                         & \name                               & \textbf{0.9029} & 0.9443          & \textbf{0.9303} & \textbf{0.9372} & 0.1937          & \textbf{0.0697} & \textbf{0.9893} \\
      \midrule
      \multirow{6}{*}{$\mathcal{D}_{2}$} & Pied-Piper~\cite{ma2023pied}        & 0.7192          & \textbf{1.0000} & 0.1157          & 0.2074          & \textbf{0.0000} & 0.8843          & --              \\
                                         & Zhou et al.~\cite{zhou2024stop}     & 0.3307          & 0.1510          & 0.2397          & 0.1853          & 0.6269          & 0.7603          & --              \\
                                         & CRPWarner~\cite{lin2024crpwarner}   & 0.4304          & 0.2818          & 0.5124          & 0.3636          & 0.6077          & 0.4876          & --              \\
                                         & RPHunter-Code~\cite{wu2026rphunter} & 0.8810          & 0.9832          & 0.6364          & 0.7720          & 0.0051          & 0.3636          & 0.8092          \\
                                         & GoPlus~\cite{goplus2024}            & 0.6955          & 0.5926          & 0.1322          & 0.2162          & 0.0423          & 0.8678          & --              \\
                                         & \name                               & \textbf{0.9790} & 0.9654          & \textbf{0.9697} & \textbf{0.9672} & 0.0167          & \textbf{0.0303} & \textbf{0.9961} \\
      \bottomrule
    \end{tabular}}
  \vspace{-15pt}
\end{table}

\subsubsection{Rug Pulls without Explicit Code-Level Risks.}
On $\mathcal{D}_{2}$, baselines relying on target-side contract features degrade substantially on rug pulls without explicit code-level risk patterns (\S\ref{sec:dataset}), averaging only 0.3489 F1.
Rule-based methods and GoPlus all remain below 0.37 F1, while RPHunter-Code drops to 0.6364 recall, 0.7720 F1, and 0.8092 PR-AUC.
In contrast, \name reaches 0.9790 accuracy, 0.9697 recall, 0.9672 F1-score, and 0.9961 PR-AUC, surpassing RPHunter-Code by 19.52 F1 percentage points and reducing the FNR from 0.3636 to 0.0303.
These results confirm that historical lineage evidence enables accurate deployment-time detection even when target contract code lacks explicit risk signals.

\subsection{Efficiency}
\label{sec:efficiency}

We evaluate the efficiency of \name across average online runtime, per-token timeliness, and backend data maintenance.
\tablename~\ref{tab:runtime} reports the average online runtime per target token across all methods.
\name takes 28.32 seconds on average, well below the 56-second pre-transfer window observed in \S\ref{sec:obs_sparse_target_behavior}.
GoPlus responds in 0.56 seconds via its remote API likely due to cached historical records, whereas analyzing newly deployed tokens was reported to take over five minutes~\cite{wu2026rphunter}.

\begin{table}[t]
    \small
    \centering
    \caption{Average runtime per token (\cite{wu2026rphunter}: RPHunter-Code).}
    \label{tab:runtime}
    \setlength{\tabcolsep}{4.8pt}
    \begin{tabular}{@{}lcccccc@{}}
        \toprule
        \textbf{Method}                & \cite{ma2023pied} & \cite{zhou2024stop} & \cite{lin2024crpwarner} & \cite{wu2026rphunter} & \cite{goplus2024} & \textbf{\name} \\
        \midrule
        \textbf{Mean (s)} $\downarrow$ & 15.86             & 7.32                & 66.63                   & 31.15                 & \textbf{0.56}     & 28.32          \\
        \bottomrule
    \end{tabular}
\end{table}

Across internal modules, HEBG and HTFG take 10.27 and 28.32 seconds on average, yielding 28.32 seconds under parallel execution.
GNN and MLP inference takes less than 0.01 seconds, whereas HTFG construction takes 22.39 seconds (79.1\%) for candidate bytecode matching and liquidity reconstruction.
Since these operations are independent across historical candidates, scaling up hardware resources for higher parallelism and caching historical outcomes can substantially reduce this latency.

\subsubsection{Event Definitions and Timely Prediction.}
Because attack timelines vary across tokens, we compare each evaluable rug pull token's processing time against its post-deployment risk milestones.
Investor funds face risk only after a token enters circulation or pool trading, rather than during constructor-time supply minting within the creation transaction.
We therefore evaluate (a) \emph{Effective Transfer}, the earliest post-creation transfer between non-zero addresses marking token circulation or pool seeding, and (b) \emph{First Pool Swap}, the earliest trade in a supported V2 pool marking market exposure.
On $\mathcal{D}_{1}$, \name completes detection before (a) for 94.05\% of rug pull targets and before (b) for 98.25\%, confirming timely warnings before user funds are exposed.

\subsubsection{Historical Data Ingestion Cost.}
\begin{figure}[t]
    \centering
    \includegraphics[width=\linewidth]{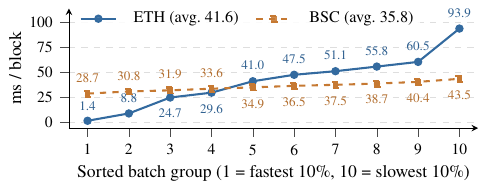}
    \caption{Historical ingestion service time.}
    \Description{Mean per-block historical ingestion service times for Ethereum and BSC, grouped into ten deciles ordered from fastest to slowest batches.}
    \label{fig:historical_ingestion}
\end{figure}

Because online screening queries an indexed historical store rather than scanning raw blocks per token, we separately measure one-time offline history construction and maintenance costs.
Auditing RPC export and MongoDB import logs across matched 100,000-block batches sorted into ten speed groups in \figurename~\ref{fig:historical_ingestion} yields an average service time of 41.58\,ms per block on Ethereum and 35.79\,ms per block on BSC.
Once synchronized, incremental updates process new blocks in tens of milliseconds without adding history-rebuild overhead to online detection.

\subsection{Ablation Study}
\label{sec:ablation}

We conduct component ablations on the primary benchmark $\mathcal{D}_{1}$ in \tablename~\ref{tab:ablation}, covering partial lineage branches and design alternatives.
Specifically, \emph{only HEBG} and \emph{only HTFG} retain solely the economic-lineage or artifact-lineage branch, respectively.
Among design variants, \emph{Heuristic} flags a target whenever any retained historical neighbor carries a positive pseudo-label.
\emph{XGBoost (w/o GNN)} replaces graph propagation with handcrafted summary statistics over the same retrieved historical evidence fed into XGBoost~\cite{chen2016xgboost}, whereas \emph{XGBoost (Target-only)} uses only target deployment attributes without historical neighbors.
\emph{w/o Pseudo-Labels} preserves both lineage graph topologies while removing all historical outcome-derived features.
\emph{Nearest-template (NT)} applies similarity-weighted voting over the top-$K$ labeled historical templates with $K\in\{5,10,30,100\}$.

\begin{table}[t]
  \small
  \centering
  \caption{Ablation results. NT denotes nearest-template voting over the top-$K$ similar historical templates.}
  \label{tab:ablation}
  \setlength{\tabcolsep}{2.6pt}
  \begin{tabular}{@{}lcccccc@{}}
    \toprule
    Setting               & Acc             & Prec            & Recall          & F1              & FPR             & FNR             \\
    \midrule
    \name (Full)          & \textbf{0.9029} & 0.9443          & 0.9303          & \textbf{0.9372} & 0.1937          & 0.0697          \\
    only HEBG             & 0.7037          & 0.9648          & 0.6355          & 0.7477          & 0.0559          & 0.3645          \\
    only HTFG             & 0.8753          & 0.9111          & 0.9324          & 0.9213          & 0.3259          & 0.0676          \\
    Heuristic             & 0.7642          & 0.7799          & \textbf{0.9715} & 0.8652          & 0.9665          & \textbf{0.0285} \\
    XGBoost (w/o GNN)     & 0.7802          & 0.9971          & 0.7200          & 0.8360          & 0.0074          & 0.2800          \\
    XGBoost (Target-only) & 0.6778          & \textbf{0.9973} & 0.5880          & 0.7385          & \textbf{0.0056} & 0.4120          \\
    w/o Pseudo-Labels     & 0.8848          & 0.9952          & 0.8563          & 0.9202          & 0.0149          & 0.1437          \\
    NT ($K=5$)            & 0.7296          & 0.8140          & 0.8463          & 0.8298          & 0.6816          & 0.1537          \\
    NT ($K=10$)           & 0.7494          & 0.8129          & 0.8811          & 0.8456          & 0.7151          & 0.1189          \\
    NT ($K=30$)           & 0.7593          & 0.8150          & 0.8938          & 0.8526          & 0.7151          & 0.1062          \\
    NT ($K=100$)          & 0.7593          & 0.8150          & 0.8938          & 0.8526          & 0.7151          & 0.1062          \\
    \bottomrule
  \end{tabular}
\end{table}

As shown in \tablename~\ref{tab:ablation}, \name (Full) achieves the best overall accuracy (0.9029) and F1-score (0.9372), outperforming both \emph{only HEBG} (0.7477 F1) and \emph{only HTFG} (0.9213 F1) while reducing the false positive rate of \emph{only HTFG} from 0.3259 to 0.1937.
Comparing \emph{XGBoost (Target-only)} with \emph{XGBoost (w/o GNN)} shows that incorporating retrieved historical evidence raises F1 from 0.7385 to 0.8360, and modeling lineage structure via GNN propagation in \name further boosts recall from 0.7200 to 0.9303 and F1 by 10.12 percentage points.
Simple non-learned aggregation is also insufficient, as \emph{Heuristic} incurs a 0.9665 FPR by treating any risky neighbor as decisive, while \emph{Nearest-template} plateaus at 0.8526 F1 ($K\ge 30$) with a 0.7151 FPR because benign and malicious tokens widely share standard contract templates.
Finally, removing historical outcome signals (\emph{w/o Pseudo-Labels}) lowers recall from 0.9303 to 0.8563 and F1 from 0.9372 to 0.9202, confirming that combining dual-lineage graph learning with historical liquidity outcomes is essential for accurate deployment-time detection.

\subsection{Analysis of Retrieved Historical Evidence}
\label{sec:evidence_analysis}

We examine how much historical context the two branches recover at deployment, how retrieval bounds and bytecode similarity organize candidate associations, and how retrieved lineage evidence supports concrete risk predictions.

\subsubsection{Evidence Availability and Complementarity}
\label{sec:evidence_availability}

On $\mathcal{D}_{1}$, HEBG recovers non-service economic lineage for 67.65\% of target tokens, while HTFG connects 93.28\% of targets to historical tokens through bytecode similarity after graph construction.
Combining both branches increases historical evidence coverage to 97.75\%, leaving only 2.25\% of targets without retrieved lineage evidence.
Together with the improved F1-score over both single-branch variants (\S\ref{sec:ablation}), these results demonstrate the complementary value of economic and artifact lineages for deployment-time detection.

\subsubsection{Retrieval Bounds and Similarity Structure}
\label{sec:sensitivity}

\begin{figure}[t]
    \centering
    \begin{minipage}[b]{0.38\linewidth}
        \centering
        \includegraphics[width=\linewidth]{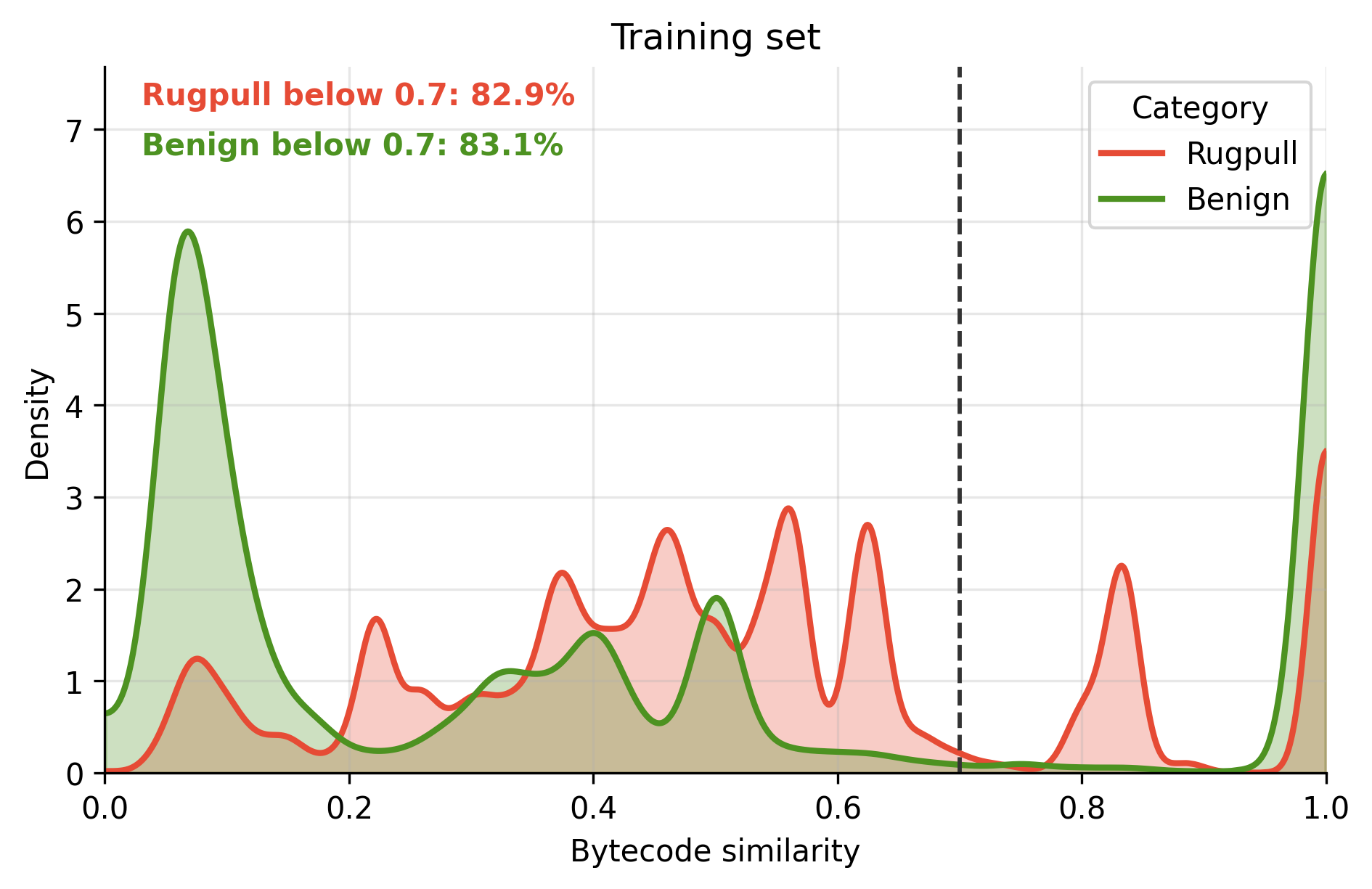}
        \caption{Code similarity KDE.}
        \label{fig:kde}
    \end{minipage}\hfill
    \begin{minipage}[b]{0.58\linewidth}
        \centering
        \includegraphics[width=0.49\linewidth]{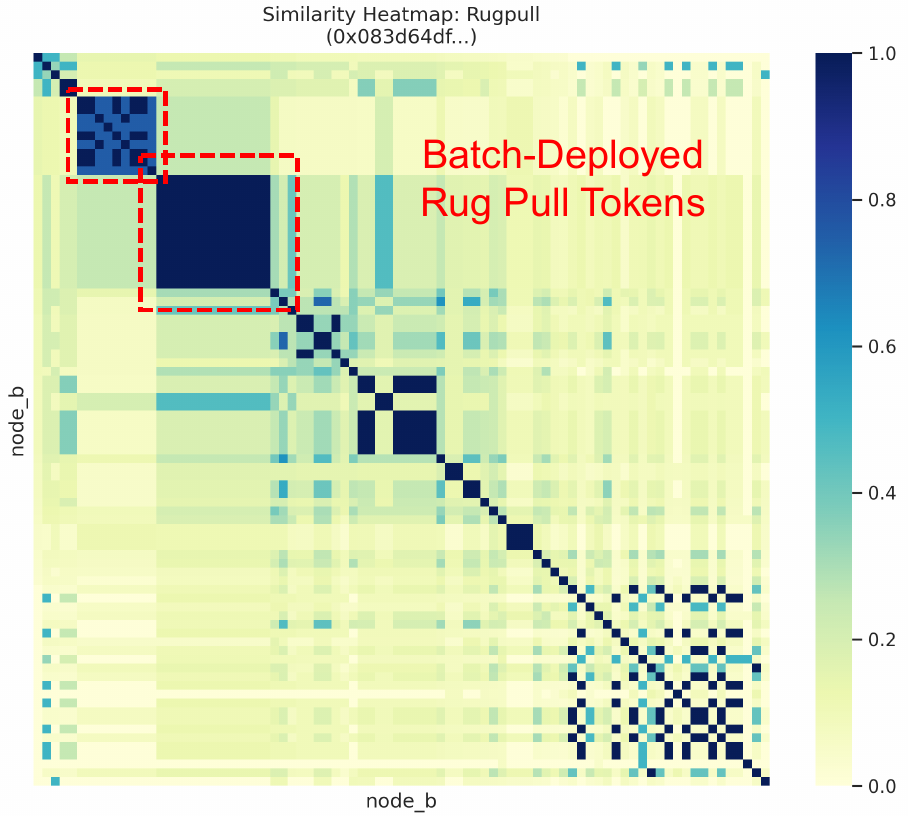}\hfill
        \includegraphics[width=0.49\linewidth]{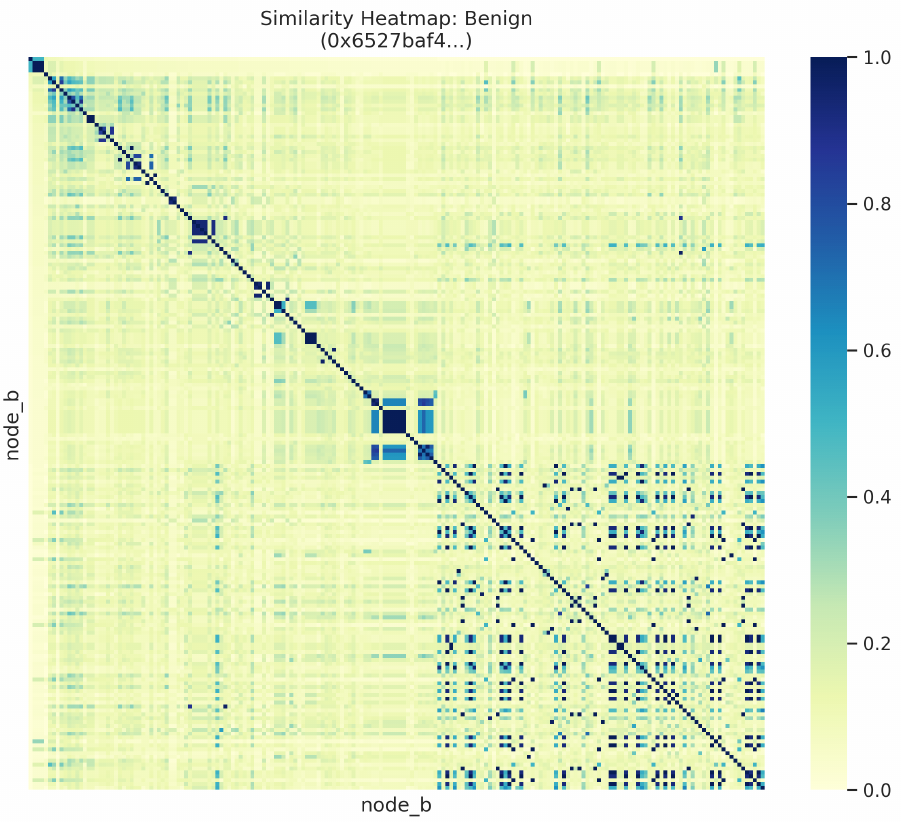}
        \caption{Similarity heatmaps (left: rug pull, right: benign).}
        \label{fig:heatmap_visualization}
    \end{minipage}
    \Description{Left figure: a training-split KDE plot of pairwise bytecode similarities showing the 0.7 threshold. Right figure: two heatmaps where the rug pull candidate pool (left) forms dense block-diagonal clusters and the benign candidate pool (right) shows a sparser pattern.}
\end{figure}

\begin{figure*}[t]
    \centering
    \subfloat[HEBG economic-lineage evidence recovery]{\includegraphics[width=0.42\linewidth]{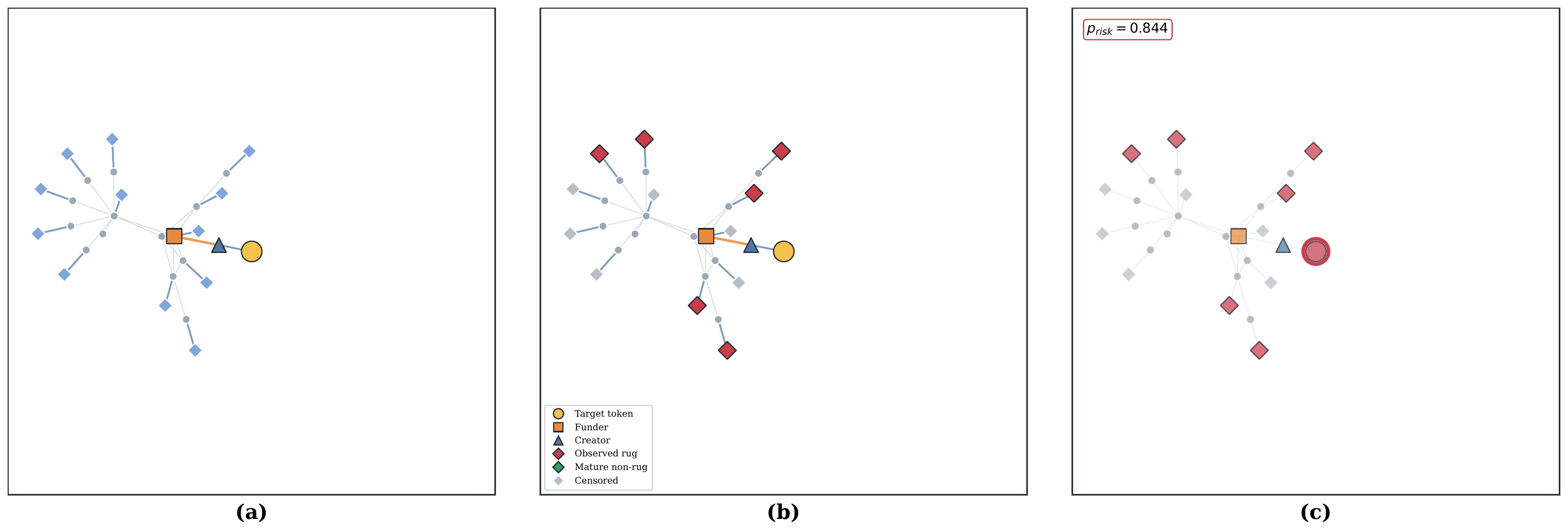}\label{fig:case_study_HEBG}}\hfill
    \subfloat[HTFG artifact-lineage evidence recovery]{\includegraphics[width=0.56\linewidth]{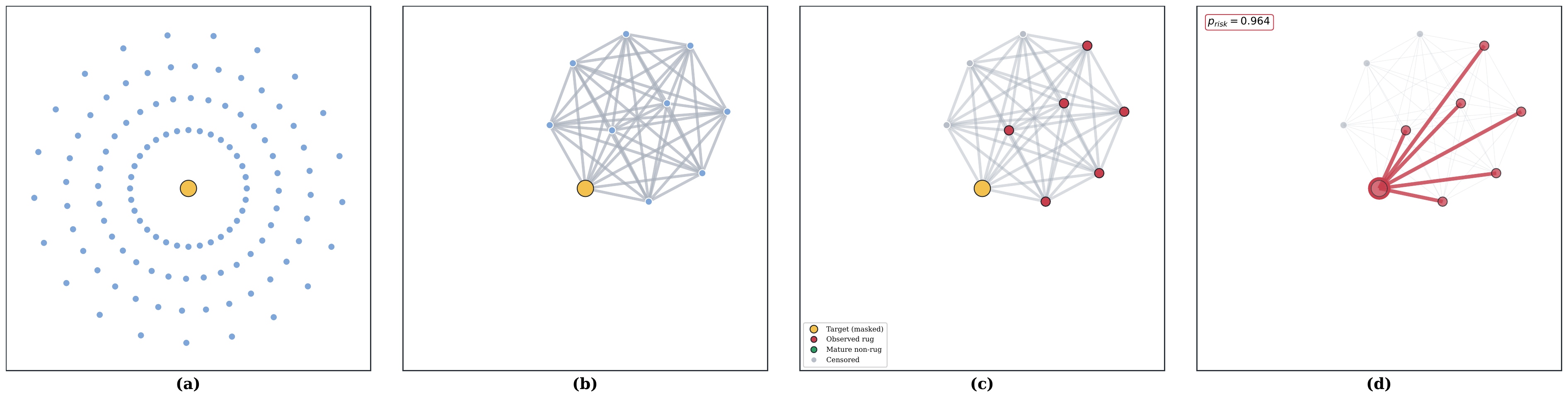}\label{fig:case_study_HTFG}}
    \caption{Historical lineage recovery and risk propagation along (a) HEBG and (b) HTFG.}
    \Description{Two multi-stage graph sequences show how HEBG and HTFG link a newly deployed target without post-deployment behavior to historical deployments, incorporate cutoff-valid outcome evidence, and produce target risk predictions.}
    \label{fig:case_study}
\end{figure*}

\begin{table}[t]
    \small
    \centering
    \caption{Sensitivity of HEBG (\(N_1\)-\(N_2\)) and HTFG (\(\Delta_g{:}\Delta_t\)) retrieval parameters.}
    \label{tab:sensitivity}
    \setlength{\tabcolsep}{3.5pt}
    \begin{tabular}{@{}llcccccc@{}}
        \toprule
        \textbf{Branch}       & \textbf{Setting} & \textbf{Acc}    & \textbf{Prec}   & \textbf{Recall} & \textbf{F1}     & \textbf{FPR}    & \textbf{FNR}    \\
        \midrule
        \multirow{4}{*}{HEBG} & 100-10           & 0.6407          & \textbf{0.9663} & 0.5515          & 0.6840          & \textbf{0.0447} & 0.4485          \\
                              & 300-30           & 0.6885          & 0.9578          & 0.6191          & 0.7380          & 0.0670          & 0.3809          \\
                              & 500-50           & \textbf{0.7226} & 0.9493          & \textbf{0.6751} & \textbf{0.7858} & 0.1099          & \textbf{0.3249} \\
                              & 1000-100         & 0.7037          & 0.9648          & 0.6355          & 0.7477          & 0.0559          & 0.3645          \\
        \midrule
        \multirow{6}{*}{HTFG} & 0.025:3          & 0.8399          & 0.8953          & 0.9012          & 0.8979          & 0.3762          & 0.0988          \\
                              & 0.05:3           & 0.8695          & 0.9018          & 0.9356          & 0.9180          & 0.3631          & 0.0644          \\
                              & 0.075:3          & \textbf{0.8918} & \textbf{0.9230} & 0.9398          & \textbf{0.9312} & \textbf{0.2775} & 0.0602          \\
                              & 0.1:1            & 0.8877          & 0.9148          & \textbf{0.9451} & 0.9292          & 0.3147          & \textbf{0.0549} \\
                              & 0.1:2            & 0.8634          & 0.9000          & 0.9287          & 0.9139          & 0.3669          & 0.0713          \\
                              & 0.1:3            & 0.8753          & 0.9111          & 0.9324          & 0.9213          & 0.3259          & 0.0676          \\
        \bottomrule
    \end{tabular}
\end{table}

\tablename~\ref{tab:sensitivity} evaluates counterparty expansion budgets \(N_1\)-\(N_2\) for HEBG and relative gas and temporal windows \(\Delta_g{:}\Delta_t\) (\(\Delta_t\) in days) for HTFG on $\mathcal{D}_{1}$.
HEBG maintains mean precision above 0.94 across budgets, with a trade-off between recall and false positives.
HTFG mean F1 varies by less than 0.04 across the tested windows.

\figurename~\ref{fig:kde} plots the KDE of pairwise bytecode similarities across training-split tokens, revealing a clear bimodal separation between unrelated contracts and near-identical template reuse.
We accordingly set the HTFG edge threshold to $0.7$, below which over 82\% of the analyzed pairs fall.

\subsubsection{Qualitative Analysis of Lineage Evidence}
\label{sec:case_study}

We further visualize local candidate clustering (\figurename~\ref{fig:heatmap_visualization}) and end-to-end risk propagation along both branches (\figurename~\ref{fig:case_study}) at deployment time.

\noindent\textbf{Local Code-Association Structure.}
Sorting local candidate pools by target similarity (\figurename~\ref{fig:heatmap_visualization}), the rug pull pool (left) exhibits dense block-diagonal clusters ($s_{ij}\approx 100\%$) typical of scripted batch issuance, whereas the benign pool (right) is markedly sparser.
Because benign tokens also reuse standard templates globally (\S\ref{sec:generalization}), HTFG couples code-similarity topology with historical outcome signals rather than flagging template reuse alone.

\noindent\textbf{Economic-Lineage Path (HEBG).}
In \figurename~\ref{fig:case_study_HEBG}, although the newly deployed target lacks transaction history, HEBG expands a two-hop funding backbone around \texttt{0x8df...c79} to link prior tokens from related accounts (a) and attaches cutoff-valid outcome features to those historical tokens while keeping the target masked (b).
GNN propagation over this annotated funding neighborhood then yields $p_{\text{risk}}=0.844$ (c), exposing creator-rotated scams through shared economic provenance.

\noindent\textbf{Artifact-Lineage Path (HTFG).}
In \figurename~\ref{fig:case_study_HTFG}, HTFG first retrieves time- and gas-matched historical candidates around the isolated target (a) and retains pairs with bytecode similarity above $0.7$ to form a local artifact graph (b).
It then attaches cutoff-valid collapse outcomes exclusively to historical neighbors while keeping the target masked (c), and applies similarity-weighted propagation to predict $p_{\text{risk}}=0.964$ (d), capturing malicious template reuse prior to trading.

\subsection{Generalization and Real-World Screening}
\label{sec:generalization_and_real_world}

\subsubsection{Entity- and Family-Disjoint Evaluation}
\label{sec:generalization}

Under the standard chronological split of $\mathcal{D}_{1}$, test targets share creators (0.25\%), non-service funders (0.37\%), or exact runtime bytecodes (0.62\%) with prior training or validation splits in less than 1\% of cases.
Meanwhile, above-threshold template overlap ($s_{ij} > 0.7$) across splits reaches 93.98\% for rug pulls and 100\% for benign tokens due to standard ERC-20 template reuse.

\begin{table}[t]
  \small
  \centering
  \caption{Family-disjoint generalization results.}
  \label{tab:generalization}
  \setlength{\tabcolsep}{3.5pt}
  \begin{tabular}{@{}lcccccc@{}}
    \toprule
    Method                              & Acc             & Prec            & Recall          & F1              & FPR             & FNR             \\
    \midrule
    RPHunter-Code~\cite{wu2026rphunter} & 0.6934          & \textbf{1.0000} & 0.6064          & 0.7397          & \textbf{0.0000} & 0.3936          \\
    \name                               & \textbf{0.8016} & 0.9972          & \textbf{0.7475} & \textbf{0.8533} & 0.0074          & \textbf{0.2525} \\
    \bottomrule
  \end{tabular}
  \vspace{-10pt}
\end{table}

\noindent\textbf{Entity- and Family-Disjoint Retraining.}
When evaluating lineage-based detection under chronological splits, we distinguish three concepts so that legitimate historical evidence is not conflated with data leakage: (i) \emph{temporal leakage}, where post-deployment behavior or future outcomes enter training or inference, strictly prevented by our block-level cutoff ($b_i < b_x$); (ii) \emph{historical lineage recurrence}, where new tokens connect to prior accounts or code templates observable before $b_x$, reflecting realistic deployment patterns motivating \name (\S\ref{sec:study}); and (iii) \emph{unseen-family generalization}, which withholds recurring scam actors and templates as an extreme stress test beyond observed campaigns rather than a prerequisite for real-world deployment.

In the \textbf{entity-disjoint} setting, keeping the $\mathcal{D}_{1}$ test split unchanged while removing all training and validation samples that share creators, non-service funders, or exact runtime bytecodes with test targets yields 0.9361 F1, nearly matching \tablename~\ref{tab:effectiveness} (0.9372 F1) and ruling out direct entity or clone memorization.
In the stricter \textbf{family-disjoint} setting, we further remove all training and validation rug pulls overlapping test creators, non-service funders, or above-threshold templates ($s_{ij} > 0.7$) and retrain from scratch (\tablename~\ref{tab:generalization}), selecting classification thresholds on the validation split to account for the shifted positive prior.
Although performance decreases under this extreme removal of historical family cues, \name retains 0.8016 accuracy and 0.8533 F1, outperforming RPHunter-Code by 10.82 accuracy and 11.36 F1 percentage points while reducing FNR from 0.3936 to 0.2525.

\subsubsection{Real-World Screening}
\label{sec:real_world}

We apply the trained \name model directly to 3,986 Ethereum fungible-token deployments from April 1 to April 7, 2025, inferring risk at creation time and tracking subsequent 365-day pool activity for retrospective evaluation.
Consistent with our pseudo-labeling criterion (\S\ref{sec:hebg_pseudo_labeling}), we define a proxy collapse event as a $\ge 99\%$ drop in a supported V2-compatible pool's reserve product from its preceding peak within 365 days.
Within this cohort, 1,350 tokens have supported pairs with sufficient \texttt{Sync} events and peak reserves for proxy evaluation, while the remaining 2,636 lack supported-pool evidence and stay in the screened cohort without being labeled benign.

Among the 1,350 evaluable deployments, \name raises 1,046 alerts and captures 954 tokens that subsequently satisfy the 365-day collapse proxy, yielding 91.20\% proxy precision, 80.03\% recall, and an 85.25\% F1-score.
Notably, 88.30\% of evaluable tokens in this window eventually experience a $\ge 99\%$ reserve-product collapse, reflecting the highly skewed baseline risk of uncurated live deployments, while the remaining 92 alerts do not cross the 99\% collapse threshold within one year.

These results support using \name for deployment-time risk screening when newly launched tokens lack observable behavioral histories.
Because a reserve-product collapse proxy cannot by itself separate malicious rug pulls from abandoned or failed launches, deployment-time alerts should be treated as prioritized candidates for early inspection and downstream monitoring rather than verified rug pull labels or autonomous enforcement (\S\ref{sec:discussion}).

\section{Discussion}
\label{sec:discussion}

\noindent\textbf{Cold-start and lineage dependence.}
While attackers could evade \name at deployment using fresh accounts, unlinked funding, and novel templates, sustaining full lineage evasion across repeated launches is operationally costly (\S\ref{sec:obs_economic_lineage_reuse}--\S\ref{sec:obs_artifact_lineage}), allowing HEBG and HTFG to jointly cover 97.75\% of targets on $\mathcal{D}_{1}$ (\S\ref{sec:evidence_availability}). Moreover, withholding recurring scam actors and templates during training (\S\ref{sec:generalization}) confirms that \name generalizes to unseen scam families (0.8533 F1) rather than memorizing prior campaigns. For the remaining 2.25\% of targets without retrieved lineage evidence, future work could integrate \name with static analysis or post-launch monitoring.

\noindent\textbf{Screening scope and proxy validation.}
Given sparse behavioral evidence at deployment, \name{} flags risk candidates for monitoring rather than confirming malicious intent. In the wild (\S\ref{sec:real_world}), the massive deployment scale, lack of ground truth, and need for manual off-chain forensics make exhaustive verification infeasible, especially when separating rug pulls from benign migrations or project failures. Our evaluation thus relies on a reserve-product drawdown proxy over tokens with sufficient supported-pool evidence, making the alert-to-collapse rate a measure of proxy agreement rather than verified precision.

\noindent\textbf{False positives and operational positioning.}
Because missed rug pulls cause irreversible losses, deployment-time screening must prioritize recall over near-zero FPR. Low-FPR baselines pay a steep recall penalty (Table~\ref{tab:effectiveness}): rule- and blacklist-based Pied-Piper and GoPlus miss 50.2\%--88.4\% of attacks, while code-only RPHunter-Code still misses 19.1\% on $\mathcal{D}_{1}$ and 36.4\% on $\mathcal{D}_{2}$. At deployment time, separating benign template or funding reuse from latent malicious intent is inherently ambiguous without sacrificing coverage. Accordingly, \name{} is designed as a high-recall first-stage triage filter—not an autonomous enforcement tool—compressing live deployments into a tractable candidate set for targeted static verification or runtime monitoring.

\section{Related Work}

\subsection{Rug Pull Analysis and Empirical Studies}

Blockchain scams have been widely studied~\cite{chen2021sadponzi,torres2019art,lin2021phishpedia,liang2024ponziguard,wu2024semantic,yang2024stole,li2022ttagn}, with recent work focusing on rug pulls. Cernera et al.~\cite{cernera2023token} report short token lifetimes, frequent liquidity withdrawals, and concentrated token creation on Ethereum and BSC. Huynh et al.~\cite{huynh2025serial} show that serial scammers reuse automated scripts and similar contract templates, while Sun et al.~\cite{sun2025sok} survey rug pull attacks and find limited effectiveness across 13 commercial tools. These studies characterize rug pulls as short-lived, batch-deployed attacks with substantial actor and code reuse. Huynh et al. retrospectively study funding networks and code reuse among known scammers. In contrast, our empirical study in \S\ref{sec:study} examines the deployment-time evidence gap and quantifies funder and bytecode-template reuse, motivating historical evidence retrieval in \name for prospective rug pull prediction on new tokens under a strict deployment-time cutoff.

\subsection{Rug Pull Detection Approaches}

{\setlength{\emergencystretch}{1em}Existing studies on rug pull detection can be broadly categorized into rule-based, transaction-based, hybrid, and commercial approaches.\par}

\textbf{Rule-based.}
These methods rely on expert knowledge and tools such as Gigahorse~\cite{grech2019gigahorse,grech2022elipmoc} to detect predefined backdoor patterns in smart contracts.
Pied-Piper~\cite{ma2023pied} detects common backdoors via static analysis and directed fuzzing, while Zhou et al.~\cite{zhou2024stop} identify multiple risks with adaptive oracles. CRPWarner~\cite{lin2024crpwarner} applies handcrafted rules based on real-world cases. However, these methods depend on known patterns and fail to generalize to zero-day or purely economic attacks, leading to high false negative rates.

\textbf{Transaction-based.}
These approaches analyze post-deployment trading and transfer behaviors.
Mazorra et al.~\cite{mazorra2022not} use statistical transaction features, Xia et al.~\cite{xia2021trade} model liquidity pool states and token distribution, and TokenScout~\cite{wu2024tokenscout} builds a temporal graph from up to 500 transfer events for GNN-based detection.
However, they require sufficient transaction history after deployment and often become applicable only after many rug pulls have already unfolded, as shown in \S\ref{sec:obs_sparse_target_behavior}.

\textbf{Hybrid.}
RPHunter~\cite{wu2026rphunter} adopts a hybrid strategy that combines rule-based contract code features with transaction graphs constructed from early transactions. At deployment, the transaction branch has no post-deployment activity to analyze. Moreover, purely economic attacks that do not involve contract vulnerabilities remain difficult to identify.

\textbf{Commercial.}
Several platforms~\cite{goplus2024,quickintel2024,solidityscan2024} provide rug pull detection based on blacklists or fixed heuristics, which are ineffective against new addresses and economically driven attacks.

In contrast, \name leverages historical information from both economic lineage and artifact reuse, which are difficult to evade simultaneously, enabling effective detection at token deployment.

\section{Conclusion}

We present \name, a deployment-time framework for rug pull detection under sparse target-side evidence. Rather than waiting for a newly deployed token to exhibit post-deployment behavior, \name recovers predictive evidence from historically available on-chain lineages. Specifically, it fuses funder-centered economic lineage via HEBG and bytecode-related artifact lineage via HTFG while enforcing a strict deployment-time cutoff. Experiments confirm that this lineage evidence enables accurate and timely detection, even for rug pull tokens without explicit code-level risk patterns.
More broadly, our findings highlight the potential of historical lineage tracing for early-stage risk detection under limited target-side evidence.

\clearpage
\balance
\bibliographystyle{ACM-Reference-Format}
\bibliography{main}

\end{document}